\documentclass[conference]{IEEEtran}

\usepackage[T1]{fontenc}
\usepackage{amsmath,amssymb}
\usepackage{graphicx}
\usepackage{booktabs}
\usepackage{multirow}
\usepackage{xcolor}
\usepackage{url}
\usepackage{tikz}
\usetikzlibrary{arrows.meta,calc}
\usepackage[hidelinks]{hyperref}

\definecolor{kanblue}{HTML}{2A78D6}
\definecolor{kanorange}{HTML}{EB6834}
\definecolor{kanaqua}{HTML}{1BAF7A}

\begin{document}

\title{KAN-WiFi: Benchmarking Kolmogorov--Arnold Networks for Wi-Fi CSI-Based Human Activity Recognition}

\author{
\IEEEauthorblockN{Thai Duy Quy$^{*}$}
\IEEEauthorblockA{Faculty of Information Technology\\
Dalat University\\
Lam Dong, Vietnam\\
quytd@dlu.edu.vn\\
$^{*}$Corresponding author}
\and
\IEEEauthorblockN{Hoang-Thang Ta}
\IEEEauthorblockA{University of Information Technology\\
Vietnam National University Ho Chi Minh City\\
Ho Chi Minh City, Vietnam\\
thangth@uit.edu.vn}
\and
\IEEEauthorblockN{Ervin Yohannes}
\IEEEauthorblockA{Informatics, Faculty of Engineering\\
State University of Surabaya\\
Surabaya, Indonesia\\
ervinyohannes@unesa.ac.id}
}

\maketitle

\begin{abstract}
Wi-Fi channel state information (CSI) enables device-free, privacy-preserving human activity recognition (HAR). Kolmogorov--Arnold Networks (KANs) replace the fixed activations of multilayer perceptrons (MLPs) with learnable univariate functions, but the many published KAN variants have not been evaluated on Wi-Fi sensing. We present KAN-WiFi, a benchmark of ten KAN variants with different basis functions, trained under one pipeline on CSI amplitude from three datasets---MultiEnv (three environments), StanWiFi and our MINE lab dataset---and compared with a small and a parameter-matched MLP, a 1D CNN and a BiLSTM. Within an environment, every KAN outperforms the small MLP on MultiEnv, but on MINE lab the small MLP beats six of the ten KANs, and StanWiFi does not separate the models because accuracy saturates near 100\% under its random window-level split. A parameter-matched MLP performs within the range of the KANs, the 1D CNN is the most accurate model on every dataset, and the differences among the leading KANs are within the uncertainty of a single split. A controlled ablation shows that normalization and residual design, not only the basis, determine the ranking. A recording-level split removes the StanWiFi saturation and lowers KAN accuracy by a few points, whereas on MINE lab the measured window overlap does not translate into a measurable accuracy gain. In cross-environment tests on MultiEnv all KANs remain below the majority-class rate, even with unlabeled target-environment normalization. Code and protocols are available at \url{https://github.com/thai-duy-quy/KAN-WiFI}.
\end{abstract}


\section{Introduction}

Human activity recognition (HAR) underpins applications such as elderly fall detection, smart homes and health monitoring. Camera-based solutions raise privacy concerns and fail in darkness or occlusion, and wearable sensors require users to carry a device. Wi-Fi sensing avoids both problems: as a person moves, the multipath propagation between a Wi-Fi transmitter and receiver changes, and these changes are visible in the channel state information (CSI) reported by commodity network interface cards~\cite{halperin2011tool,ma2019survey,liu2020survey}. Because Wi-Fi infrastructure is already ubiquitous, CSI-based HAR is device-free, low-cost and privacy-preserving~\cite{wang2015carm,yousefi2017survey}.

Early CSI-based systems relied on handcrafted features and classical classifiers~\cite{wang2014eeyes,wang2015carm,alsaify2022framework}. Deep learning has since become dominant, with convolutional, recurrent and attention-based models reaching accuracies close to 100\% on public benchmarks~\cite{chen2019ablstm,moshiri2021csi,li2021that,islam2023stc,yang2023sensefi,quy2025pacsi}. These models are typically large, behave as black boxes, and are built on multilayer perceptron (MLP) style layers with fixed activations, whose expressive power rests on the universal approximation theorem~\cite{cybenko1989,hornik1989}.

Kolmogorov--Arnold Networks (KANs)~\cite{liu2024kan} offer an alternative grounded in the Kolmogorov--Arnold representation theorem. Instead of fixed activations on nodes, a KAN places a learnable univariate function on every edge, and nodes simply sum their inputs. The original KAN parameterizes each function with B-splines; numerous variants have since replaced the spline basis with radial basis functions~\cite{li2024fastkan,fasterkan}, orthogonal polynomials~\cite{ss2024chebykan,jacobikan}, Fourier series~\cite{fourierkan}, wavelets~\cite{bozorgasl2024wavkan}, ReLU combinations~\cite{qiu2024relukan}, rational functions~\cite{aghaei2024rkan,yang2024kat} and combinations thereof~\cite{ta2024bsrbf,ta2024fckan}. These variants were mostly evaluated on function fitting and image benchmarks such as MNIST, and a fair comparison with MLPs remains debated~\cite{yu2024kanormlp}. Their behaviour on wireless sensing data---high-dimensional, noisy, non-stationary time series recorded in specific rooms---is unknown.

This paper fills that gap with \emph{KAN-WiFi}, a systematic benchmark of KANs for CSI-based HAR. Our contributions are:
\begin{itemize}
  \item We implement ten KAN variants spanning seven basis-function families in one shared PyTorch code base and evaluate them under an identical pipeline (Fig.~\ref{fig:pipeline}) on three CSI datasets---MultiEnv with its three environments, StanWiFi, and our MINE lab dataset---together with four non-KAN baselines: a small MLP, a parameter-matched MLP, a 1D CNN and a BiLSTM.
  \item We run a controlled ablation that gives every basis the same input normalization and no residual branch, with and without BatchNorm, to separate the effect of the basis from the other design choices of the published variants.
  \item We measure the overlap between training and validation windows under the random window-level splits that are common for StanWiFi and MINE lab, and quantify its effect on accuracy by comparing them with recording-level splits.
  \item We evaluate cross-environment generalization on MultiEnv, with and without unsupervised target-environment normalization and AdaBN.
\end{itemize}
We do not evaluate interpretability, which is a main motivation for KANs; our claims concern accuracy, robustness and cost under the tested pipeline only.

The rest of the paper is organised as follows. Section~\ref{sec:related} reviews related work, Section~\ref{sec:method} introduces KANs, the ten variants and the pipeline, Section~\ref{sec:data} describes the datasets and splits, Section~\ref{sec:setup} the experimental setup, and Section~\ref{sec:results} presents and discusses the results. Section~\ref{sec:limits} discusses limitations, and Section~\ref{sec:conclusion} concludes.

\section{Related Work}\label{sec:related}

\subsection{Wi-Fi CSI-Based Activity Recognition}
The release of tools that expose CSI from commodity Intel 5300 NICs~\cite{halperin2011tool} triggered a large body of work on Wi-Fi sensing, surveyed in~\cite{ma2019survey,liu2020survey,yousefi2017survey}. E-eyes~\cite{wang2014eeyes} identified location-oriented activities from CSI amplitude profiles, and CARM~\cite{wang2015carm,wang2017carm} linked CSI dynamics to movement speed through a CSI-speed model. Alsaify et al.\ released the MultiEnv dataset~\cite{alsaify2020multienv} and an SVM-based multi-environment framework~\cite{alsaify2022framework}. Deep models subsequently improved accuracy: Chen et al.~\cite{chen2019ablstm} combined bidirectional LSTMs~\cite{hochreiter1997lstm} with attention, Moshiri et al.~\cite{moshiri2021csi} converted CSI into images for 2D CNNs, THAT~\cite{li2021that} introduced a two-stream convolution-augmented Transformer, STC-NLSTMNet~\cite{islam2023stc} combined spatio-temporal convolutions with nested LSTMs, PA-CSI~\cite{quy2025pacsi} fused CSI amplitude and phase with multi-scale convolution, attention and gated residual networks, reporting 98.4--99.5\% accuracy on the three MultiEnv environments, and BiTCN~\cite{quy2026bitcn} models CSI sequences with bidirectional temporal convolutional networks. Newer datasets record CSI from Wi-Fi 6 devices in several environments~\cite{thai2026wifi6}. Generalization across environments and users remains a central challenge, addressed by adversarial domain adaptation~\cite{jiang2018ei}, domain-independent features~\cite{zheng2019widar3}, and attention-enhanced decomposition of CSI into static and dynamic components (SD$^2$A-Net~\cite{quy2026sd2anet}). SenseFi~\cite{yang2023sensefi} benchmarked MLP, CNN, RNN and Transformer models on four public CSI datasets; our work extends this benchmarking perspective to the KAN family.

\subsection{Kolmogorov--Arnold Networks and Their Variants}
Liu et al.~\cite{liu2024kan,pykan} proposed KANs with B-spline edge functions and showed improved accuracy and interpretability on scientific function-fitting tasks. Efficient-KAN~\cite{efficientkan} reformulated the layer as dense matrix operations to make training practical. Li~\cite{li2024fastkan,fastkan_code} showed that cubic B-splines are well approximated by Gaussian radial basis functions (FastKAN), and FasterKAN~\cite{fasterkan} replaced the Gaussian with a cheaper reflectional switch function. Polynomial variants use Chebyshev~\cite{ss2024chebykan,chebykan_code} and Jacobi~\cite{jacobikan} bases; FourierKAN~\cite{fourierkan} uses a truncated Fourier series; Wav-KAN~\cite{bozorgasl2024wavkan,wavkan_code} uses wavelets with learnable scale and translation; ReLU-KAN~\cite{qiu2024relukan} builds bumps from ReLU products; and rational KANs~\cite{aghaei2024rkan,yang2024kat} use Pad\'e-type rational functions. BSRBF-KAN~\cite{ta2024bsrbf,bsrbf_code} and FC-KAN~\cite{ta2024fckan} combine several bases, and Ta et al.~\cite{ta2025fasttrig} combine fast activations such as ReLU with trigonometric functions to obtain GPU-friendly KANs. Because KAN layers need many more parameters than linear layers, PRKAN~\cite{ta2025prkan} reduces their parameter count to that of MLP layers. Yu et al.~\cite{yu2024kanormlp} found that, under matched parameters or FLOPs, MLPs often match or beat KANs outside symbolic regression---a finding we revisit for CSI data.

\subsection{KANs for Time Series and Sensing}
KANs have been applied to time-series forecasting~\cite{vacarubio2024kants} and, in recurrent form, to temporal modelling (TKAN~\cite{genet2024tkan}). These studies focus on low-dimensional signals and usually evaluate one variant. We are not aware of prior work that compares many KAN variants on Wi-Fi CSI, whose inputs have thousands of features and strong correlations across subcarriers and time.

\section{Method}\label{sec:method}

\subsection{CSI Representation}
For a link with $N_t$ transmit and $N_r$ receive antennas, a Wi-Fi receiver reports, for each packet $t$ and subcarrier $f$, a complex channel response $H_{a}(f,t)=|H_{a}(f,t)|e^{j\angle H_{a}(f,t)}$ for every antenna pair $a\in\{1,\dots,N_tN_r\}$~\cite{halperin2011tool,ma2019survey}. Human motion changes path lengths and thus modulates $|H_a(f,t)|$. We use the amplitude only and arrange one sample as a matrix $\mathbf{X}\in\mathbb{R}^{T\times C}$, where $T$ is the number of packets in the activity window and $C=30N_tN_r$ the number of (antenna pair, subcarrier) streams of the Intel 5300 NIC.

\subsection{Kolmogorov--Arnold Networks}
The Kolmogorov--Arnold representation theorem states that any continuous function $f:[0,1]^n\to\mathbb{R}$ can be written as
\begin{equation}
f(\mathbf{x})=\sum_{q=1}^{2n+1}\Phi_q\!\left(\sum_{p=1}^{n}\phi_{q,p}(x_p)\right),
\end{equation}
a finite composition of univariate functions and addition~\cite{liu2024kan}. KANs generalize this two-level structure to arbitrary width and depth. A KAN layer with $d_\text{in}$ inputs and $d_\text{out}$ outputs computes
\begin{equation}\label{eq:kanlayer}
y_j=\sum_{i=1}^{d_\text{in}}\phi_{j,i}(x_i),\qquad j=1,\dots,d_\text{out},
\end{equation}
where each $\phi_{j,i}$ is a learnable univariate function. In practice, $\phi_{j,i}$ is a linear combination of $K$ fixed or partially learnable basis functions $\{b_k\}$,
\begin{equation}\label{eq:basis}
\phi_{j,i}(x)=\sum_{k=1}^{K}c_{j,i,k}\,b_k(x),
\end{equation}
optionally plus a residual term $w_{j,i}\,\sigma(x)$ with $\sigma$ the SiLU activation~\cite{elfwing2017silu}. A KAN layer therefore has $\mathcal{O}(d_\text{in}d_\text{out}K)$ parameters, $K$ times more than a linear layer of the same shape. The variants below differ only in the choice of $b_k$ and in how inputs are mapped into the basis' domain.

\subsection{The Ten KAN Variants}\label{sec:variants}
All variants are implemented in one file with a shared interface, following the original implementations cited for each. Table~\ref{tab:variants} summarizes them, and the bottom panel of Fig.~\ref{fig:pipeline} sketches each basis.

\textbf{(1) EfficientKAN}~\cite{liu2024kan,efficientkan} uses B-splines $B_k$ of order 3 on a uniform grid of $G=5$ intervals over $[-1,1]$, plus a SiLU residual:
$\phi(x)=w_b\,\sigma(x)+w_s\sum_{k=1}^{G+3}c_kB_k(x)$.

\textbf{(2) FastKAN}~\cite{li2024fastkan} applies layer normalization~\cite{ba2016layernorm} and Gaussian radial basis functions on 8 centres $g_k$ in $[-2,2]$: $b_k(x)=\exp\!\left(-((x-g_k)/h)^2\right)$, plus a SiLU residual.

\textbf{(3) FasterKAN}~\cite{fasterkan} replaces the Gaussian by the reflectional switch function $b_k(x)=1-\tanh^2\!\left((x-g_k)/h\right)$ on 8 centres in $[-2,2]$ with $1/h=1.5$, after layer normalization.

\textbf{(4) BSRBF-KAN}~\cite{ta2024bsrbf} sums a cubic B-spline basis and a Gaussian basis on the same number of centres: $b_k(x)=B_k(x)+\exp(-((x-g_k)/h)^2)$, plus a SiLU residual, after layer normalization.

\textbf{(5) ChebyKAN}~\cite{ss2024chebykan,chebykan_code} uses Chebyshev polynomials of the first kind up to degree 4 on squashed inputs: $b_n(x)=T_n(\tanh x)=\cos(n\arccos(\tanh x))$.

\textbf{(6) JacobiKAN}~\cite{jacobikan} uses Jacobi polynomials $P_n^{(\alpha,\beta)}(\tanh x)$ up to degree 4 with $\alpha=\beta=1$, computed by the standard three-term recurrence.

\textbf{(7) FourierKAN}~\cite{fourierkan} uses a truncated Fourier series with 5 frequencies: $\phi(x)=\sum_{k=1}^{5}a_k\cos(kx)+b_k\sin(kx)$, plus a bias.

\textbf{(8) WavKAN}~\cite{bozorgasl2024wavkan} uses a single Mexican-hat wavelet per edge with learnable scale $s_{j,i}$ and translation $\tau_{j,i}$, $\phi_{j,i}(x)=w_{j,i}\,\psi\!\left((x-\tau_{j,i})/s_{j,i}\right)$ with $\psi(t)\propto(t^2-1)e^{-t^2/2}$, plus a SiLU residual and batch normalization~\cite{ioffe2015bn} of the layer output.

\textbf{(9) ReLU-KAN}~\cite{qiu2024relukan} maps inputs to $(0,1)$ by $\tilde{x}=\mathrm{sigmoid}(x)$ and uses squared bumps $b_k(\tilde{x})=\left[r\,\mathrm{ReLU}(\tilde{x}-s_k)\,\mathrm{ReLU}(e_k-\tilde{x})\right]^2$ with learnable $s_k,e_k$, $G=5$, $k=3$ and normalizing constant $r=4G^2/(k+1)^2$.

\textbf{(10) RationalKAN}~\cite{aghaei2024rkan,yang2024kat} uses a safe Pad\'e approximant per edge, $\phi(x)=P(\tilde{x})/(1+|Q(\tilde{x})|)$ with $\tilde{x}=\tanh x$, $\deg P=3$ and $\deg Q=2$ ($Q$ without constant term), plus a SiLU residual.

For variants whose basis expects a bounded input (5, 6, 7, 9, 10), we insert a layer normalization between consecutive KAN layers.

\begin{table}[t]
\centering
\caption{The ten KAN variants. $K$: learnable coefficients per edge (excluding residual weights).}
\label{tab:variants}
\setlength{\tabcolsep}{3pt}
\begin{tabular}{@{}llcl@{}}
\toprule
Variant & Basis family & $K$ & Input mapping \\
\midrule
EfficientKAN & B-spline (cubic) & 8 & identity \\
FastKAN & Gaussian RBF & 8 & LayerNorm \\
FasterKAN & Reflectional switch & 8 & LayerNorm \\
BSRBF-KAN & B-spline + Gaussian RBF & 8 & LayerNorm \\
ChebyKAN & Chebyshev polynomial & 5 & $\tanh$ \\
JacobiKAN & Jacobi polynomial & 5 & $\tanh$ \\
FourierKAN & Fourier series & 10 & identity \\
WavKAN & Mexican-hat wavelet & 3 & identity \\
ReLU-KAN & Squared ReLU bump & 8 & sigmoid \\
RationalKAN & Rational (Pad\'e) & 6 & $\tanh$ \\
\bottomrule
\end{tabular}
\end{table}

\subsection{KAN-WiFi Pipeline}
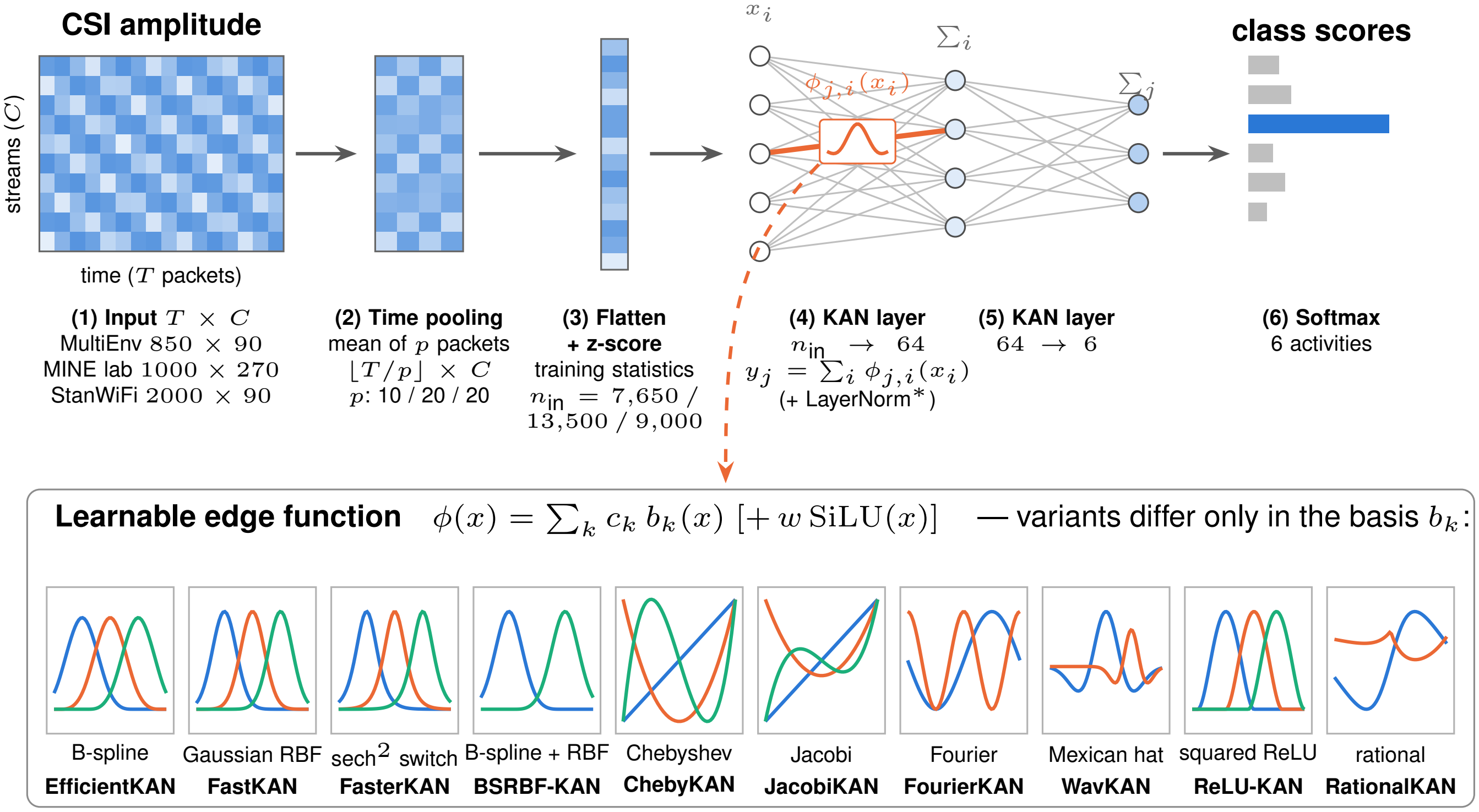
\begin{figure*}[t]
\centering
\resizebox{\textwidth}{!}{
\begin{tikzpicture}[font=\sffamily\scriptsize, >={Stealth[length=1.8mm]},
  arr/.style={->, thick, black!65},
  node_/.style={circle, draw=black!70, fill=white, inner sep=0pt, minimum size=1.6mm},
  stagelbl/.style={align=center, anchor=north, font=\sffamily\tiny, text width=#1},
  stagelbl/.default=1.6cm]

\foreach \i in {0,...,15}{\foreach \j in {0,...,9}{
  \pgfmathtruncatemacro{\v}{12+68*abs(sin(\i*41+\j*67))}
  \fill[kanblue!\v] (\i*0.125, \j*0.16) rectangle ++(0.125, 0.16);}}
\draw[black!60] (0,0) rectangle (2.0,1.6);
\node[above] at (1.0,1.6) {\textbf{CSI amplitude}};
\node[below, font=\sffamily\tiny] at (1.0,0) {time ($T$ packets)};
\node[rotate=90, above, font=\sffamily\tiny] at (0,0.8) {streams ($C$)};
\node[stagelbl=2.0cm] at (1.0,-0.35) {\textbf{(1) Input} $T\times C$\\ MultiEnv $850\times90$\\ MINE lab $1000\times270$\\ StanWiFi $2000\times90$};

\draw[arr] (2.1,0.8) -- (2.6,0.8);
\foreach \i in {0,...,3}{\foreach \j in {0,...,9}{
  \pgfmathtruncatemacro{\v}{25+45*abs(sin(\i*97+\j*67))}
  \fill[kanblue!\v] (2.75+\i*0.18, \j*0.16) rectangle ++(0.18, 0.16);}}
\draw[black!60] (2.75,0) rectangle (3.47,1.6);
\node[stagelbl=1.75cm] at (3.11,-0.35) {\textbf{(2) Time pooling}\\ mean of $p$ packets\\ $\lfloor T/p\rfloor\times C$\\ $p$: 10 / 20 / 20};

\draw[arr] (3.6,0.8) -- (4.4,0.8);
\foreach \j in {0,...,13}{
  \pgfmathtruncatemacro{\v}{15+60*abs(sin(\j*53))}
  \fill[kanblue!\v] (4.6, -0.15+\j*0.135) rectangle ++(0.22, 0.135);}
\draw[black!60] (4.6,-0.15) rectangle (4.82,1.74);
\node[stagelbl] at (4.71,-0.35) {\textbf{(3) Flatten + z-score}\\ training statistics\\ $n_\text{in}=7{,}650\,/$\\ $13{,}500\,/\,9{,}000$};

\draw[arr] (5.0,0.8) -- (5.6,0.8);
\foreach \a in {0,...,4}{\coordinate (in\a) at (5.9, 0.0+\a*0.4);}
\foreach \b in {0,...,3}{\coordinate (h\b) at (7.5, 0.2+\b*0.4);}
\foreach \c in {0,...,2}{\coordinate (o\c) at (9.0, 0.4+\c*0.4);}
\foreach \a in {0,...,4}{\foreach \b in {0,...,3}{\draw[black!25] (in\a) -- (h\b);}}
\foreach \b in {0,...,3}{\foreach \c in {0,...,2}{\draw[black!25] (h\b) -- (o\c);}}
\draw[kanorange, very thick] (in2) -- (h2);
\node[draw=kanorange, fill=white, rounded corners=1pt, minimum width=0.62cm, minimum height=0.36cm, inner sep=0pt]
  (phi) at ($(in2)!0.5!(h2)$) {};
\begin{scope}[shift={(phi.center)}, x=0.25cm, y=0.12cm]
  \draw[kanorange, thick, domain=-1:1, samples=30] plot (\x, {1.4*(1-(2.2*\x)^2)*exp(-(2.2*\x)^2/2)-0.2});
\end{scope}
\node[kanorange, above=1pt, font=\sffamily\tiny] at (phi.north) {$\phi_{j,i}(x_i)$};
\foreach \a in {0,...,4}{\node[node_] at (in\a) {};}
\foreach \b in {0,...,3}{\node[node_, fill=kanblue!15] at (h\b) {};}
\foreach \c in {0,...,2}{\node[node_, fill=kanblue!35] at (o\c) {};}
\node[font=\sffamily\tiny, black!60] at (5.9,1.95) {$x_i$};
\node[font=\sffamily\tiny, black!60] at (7.5,1.75) {$\sum_i$};
\node[font=\sffamily\tiny, black!60] at (9.0,1.35) {$\sum_j$};
\node[stagelbl=2.0cm] at (6.7,-0.35) {\textbf{(4) KAN layer}\\ $n_\text{in}\rightarrow 64$\\ $y_j=\sum_i \phi_{j,i}(x_i)$\\ (+ LayerNorm$^{*}$)};
\node[stagelbl=1.3cm] at (8.25,-0.35) {\textbf{(5) KAN layer}\\ $64 \rightarrow 6$};

\draw[arr] (9.2,0.8) -- (9.75,0.8);
\foreach \k/\w in {0/0.25, 1/0.35, 2/1.15, 3/0.2, 4/0.3, 5/0.15}{
  \fill[black!25] (9.9, 1.45-\k*0.24) rectangle ++(\w, 0.15);}
\fill[kanblue] (9.9, 1.45-2*0.24) rectangle ++(1.15, 0.15);
\node[above] at (10.5,1.6) {\textbf{class scores}};
\node[stagelbl] at (10.5,-0.35) {\textbf{(6) Softmax}\\ 6 activities};

\draw[black!45, rounded corners=3pt] (-0.1,-1.95) rectangle (11.75,-4.55);
\node[anchor=west] at (0.0,-2.2) {\textbf{Learnable edge function}\quad
  $\phi(x)=\sum_k c_k\,b_k(x)\;[+\,w\,\mathrm{SiLU}(x)]$ \quad --- variants differ only in the basis $b_k$:};
\draw[kanorange, dashed, thick, ->] (phi.south west) .. controls (5.7,0.0) and (5.62,-0.6) .. (5.62,-1.9);

\newcommand{\basisplot}[3]{
  \pgfmathsetmacro{\cx}{0.58+#1*1.165}
  \draw[black!30] (\cx-0.52,-3.95) rectangle (\cx+0.52,-2.75);
  \node[font=\sffamily\tiny, align=center] at (\cx,-4.12) {#2};
  \node[font=\sffamily\tiny\bfseries, align=center] at (\cx,-4.38) {#3};}
\basisplot{0}{B-spline}{EfficientKAN}
\basisplot{1}{Gaussian RBF}{FastKAN}
\basisplot{2}{sech$^2$ switch}{FasterKAN}
\basisplot{3}{B-spline + RBF}{BSRBF-KAN}
\basisplot{4}{Chebyshev}{ChebyKAN}
\basisplot{5}{Jacobi}{JacobiKAN}
\basisplot{6}{Fourier}{FourierKAN}
\basisplot{7}{Mexican hat}{WavKAN}
\basisplot{8}{squared ReLU}{ReLU-KAN}
\basisplot{9}{rational}{RationalKAN}

\tikzset{bp/.style={shift={(#1,-3.35)}, x=0.46cm, y=0.5cm}}
\begin{scope}[bp=0.58]   
  \foreach \g/\c in {-0.5/kanblue, 0/kanorange, 0.5/kanaqua}{
    \draw[\c, thick, domain=-1:1, samples=60] plot (\x, {2.25*ifthenelse(abs((\x-\g)/0.45)<1,
      2/3-((\x-\g)/0.45)^2+abs((\x-\g)/0.45)^3/2, max(0,2-abs((\x-\g)/0.45))^3/6)-0.8});}
\end{scope}
\begin{scope}[bp=1.745]  
  \foreach \g/\c in {-0.5/kanblue, 0/kanorange, 0.5/kanaqua}{
    \draw[\c, thick, domain=-1:1, samples=60] plot (\x, {1.6*exp(-((\x-\g)/0.3)^2)-0.8});}
\end{scope}
\begin{scope}[bp=2.91]   
  \foreach \g/\c in {-0.5/kanblue, 0/kanorange, 0.5/kanaqua}{
    \draw[\c, thick, domain=-1:1, samples=60] plot (\x, {1.6*(1-tanh((\x-\g)/0.25)^2)-0.8});}
\end{scope}
\begin{scope}[bp=4.075]  
  \foreach \g/\c in {-0.5/kanblue, 0.5/kanaqua}{
    \draw[\c, thick, domain=-1:1, samples=60] plot (\x, {0.8*(1.5*ifthenelse(abs((\x-\g)/0.45)<1,
      2/3-((\x-\g)/0.45)^2+abs((\x-\g)/0.45)^3/2, max(0,2-abs((\x-\g)/0.45))^3/6)
      + exp(-((\x-\g)/0.3)^2))-0.8});}
\end{scope}
\begin{scope}[bp=5.24]   
  \draw[kanblue, thick, domain=-1:1, samples=40] plot (\x, {\x});
  \draw[kanorange, thick, domain=-1:1, samples=40] plot (\x, {2*(\x)^2-1});
  \draw[kanaqua, thick, domain=-1:1, samples=60] plot (\x, {4*(\x)^3-3*\x});
\end{scope}
\begin{scope}[bp=6.405]  
  \draw[kanblue, thick, domain=-1:1, samples=40] plot (\x, {\x});
  \draw[kanorange, thick, domain=-1:1, samples=40] plot (\x, {(5*(\x)^2-1)/4});
  \draw[kanaqua, thick, domain=-1:1, samples=60] plot (\x, {(7*(\x)^3-3*\x)/4});
\end{scope}
\begin{scope}[bp=7.57]   
  \draw[kanblue, thick, domain=-1:1, samples=60] plot (\x, {0.8*sin(180*\x)});
  \draw[kanorange, thick, domain=-1:1, samples=60] plot (\x, {0.8*cos(360*\x)});
\end{scope}
\begin{scope}[bp=8.735]  
  \draw[kanblue, thick, domain=-1:1, samples=80] plot (\x, {0.9*(1-(3.5*\x)^2)*exp(-(3.5*\x)^2/2)-0.1});
  \draw[kanorange, thick, domain=-1:1, samples=80] plot (\x, {0.6*(1-(6*(\x-0.45))^2)*exp(-(6*(\x-0.45))^2/2)-0.1});
\end{scope}
\begin{scope}[bp=9.90]   
  \foreach \s/\e/\c in {-0.9/0.1/kanblue, -0.4/0.6/kanorange, 0.0/1.0/kanaqua}{
    \draw[\c, thick, domain=-1:1, samples=80] plot (\x, {1.6*(max(0,\x-\s)*max(0,\e-\x)/((\e-\s)/2)^2)^2-0.8});}
\end{scope}
\begin{scope}[bp=11.065] 
  \draw[kanblue, thick, domain=-1:1, samples=60] plot (\x, {2.2*(1.5*\x-(\x)^3)/(1+abs(3*(\x)^2))});
  \draw[kanorange, thick, domain=-1:1, samples=60] plot (\x, {1.8*(0.6+(\x)^2-0.5*\x)/(1+abs(2*\x-(\x)^2))-0.6});
\end{scope}
\end{tikzpicture}}
\caption{The KAN-WiFi pipeline. Top: CSI amplitude is pooled over time, flattened, standardized and classified by two KAN layers; every edge carries a learnable function $\phi_{j,i}$ ($^{*}$LayerNorm between layers for bounded bases). Bottom: the basis functions $b_k$ that define the ten variants.}
\label{fig:pipeline}
\end{figure*}

Fig.~\ref{fig:pipeline} shows the pipeline shared by all models. Each raw sample $\mathbf{X}\in\mathbb{R}^{T\times C}$ is (1) taken as CSI amplitude; (2) average-pooled along time with factor $p$ to $\mathbb{R}^{\lfloor T/p\rfloor\times C}$, which suppresses high-frequency noise and reduces the input size; (3) flattened into a vector of $n_\text{in}=\lfloor T/p\rfloor\,C$ features and standardized feature-wise with the mean and standard deviation of the training split only. The vector is fed to a two-layer KAN $[n_\text{in},64,6]$ (4--5) whose outputs are class logits (6). Only the edge functions of the KAN layers differ between variants.

\subsection{Controlled Variants and Baselines}\label{sec:controlled}
The published variants differ not only in their basis: they also differ in input mapping, in whether they add a SiLU residual branch (EfficientKAN, FastKAN, BSRBF-KAN, WavKAN, RationalKAN) and in normalization---only WavKAN applies BatchNorm. To isolate the basis, we build two controlled versions of every variant. In the \emph{basis-only} version, each KAN layer is preceded by a LayerNorm and has no residual branch and no BatchNorm; each basis keeps only the squashing that defines its domain ($\tanh$ for polynomial and rational bases, sigmoid for ReLU-KAN). The \emph{basis+BN} version adds a BatchNorm after every KAN layer, as in WavKAN. We also train WavKAN with only its BatchNorm removed. FasterKAN already has the basis-only structure, so its basis-only version is identical to the original.

As non-KAN baselines we use (i) a small MLP $[n_\text{in},64,6]$ with LayerNorm and SiLU in the hidden layer; (ii) a parameter-matched MLP with 512 hidden units (3.92\,M parameters on MultiEnv, matching FasterKAN's 3.94\,M); (iii) a 1D CNN that treats the $C$ streams of the pooled $\lfloor T/p\rfloor\times C$ matrix as channels, with three convolution blocks (64, 128 and 128 filters of width 7, 5 and 3, BatchNorm, ReLU, max pooling after the first two), global average pooling and a linear classifier (0.13\,M parameters); and (iv) a bidirectional LSTM~\cite{hochreiter1997lstm} with 64 units per direction over the same matrix, whose last hidden states feed a linear classifier (0.08\,M parameters). All baselines use the same preprocessing, splits and training settings as the KANs.

\section{Datasets}\label{sec:data}

We use three datasets recorded with Intel 5300 NICs (30 subcarriers per antenna pair) and six activity classes each. Table~\ref{tab:datasets} summarizes their acquisition settings and Table~\ref{tab:activities} their activities. All models use CSI amplitude only.

\textbf{MultiEnv}~\cite{alsaify2020multienv,multienv_data} was recorded in three indoor environments: E1, an office with line of sight (LOS); E2, a hall with LOS; and E3, a room and a hall separated by an 8-cm wooden wall, i.e.\ non-line-of-sight (NLOS). A single-antenna transmitter and a three-antenna receiver were placed 3.7\,m apart~\cite{quy2025pacsi}, giving $C=90$ streams. Each environment provides 3{,}000 segmented activity samples of $T=850$ packets; class~0 (no movement) accounts for 40\% of the samples, classes~1--4 for 13.3\% each and class~5 for 6.7\%. Each sample is a separate trial, so samples share no packets (Section~\ref{sec:leak}); the same subjects, however, appear in both training and validation data.

\textbf{StanWiFi}~\cite{yousefi2017survey,stanwifi_code} was recorded in one LOS room with a one-antenna transmitter and a three-antenna receiver 3\,m apart, sampled at 1\,kHz in 20-s sessions; six participants performed six activities 20 times each~\cite{quy2025pacsi}. Following~\cite{quy2025pacsi}, recordings are time-aligned and cut into sliding windows of $T=2{,}000$ packets, giving 2{,}385 roughly balanced windows ($C=90$). Consecutive windows of the same recording overlap heavily; we observe offsets of only 80 packets between successive windows.

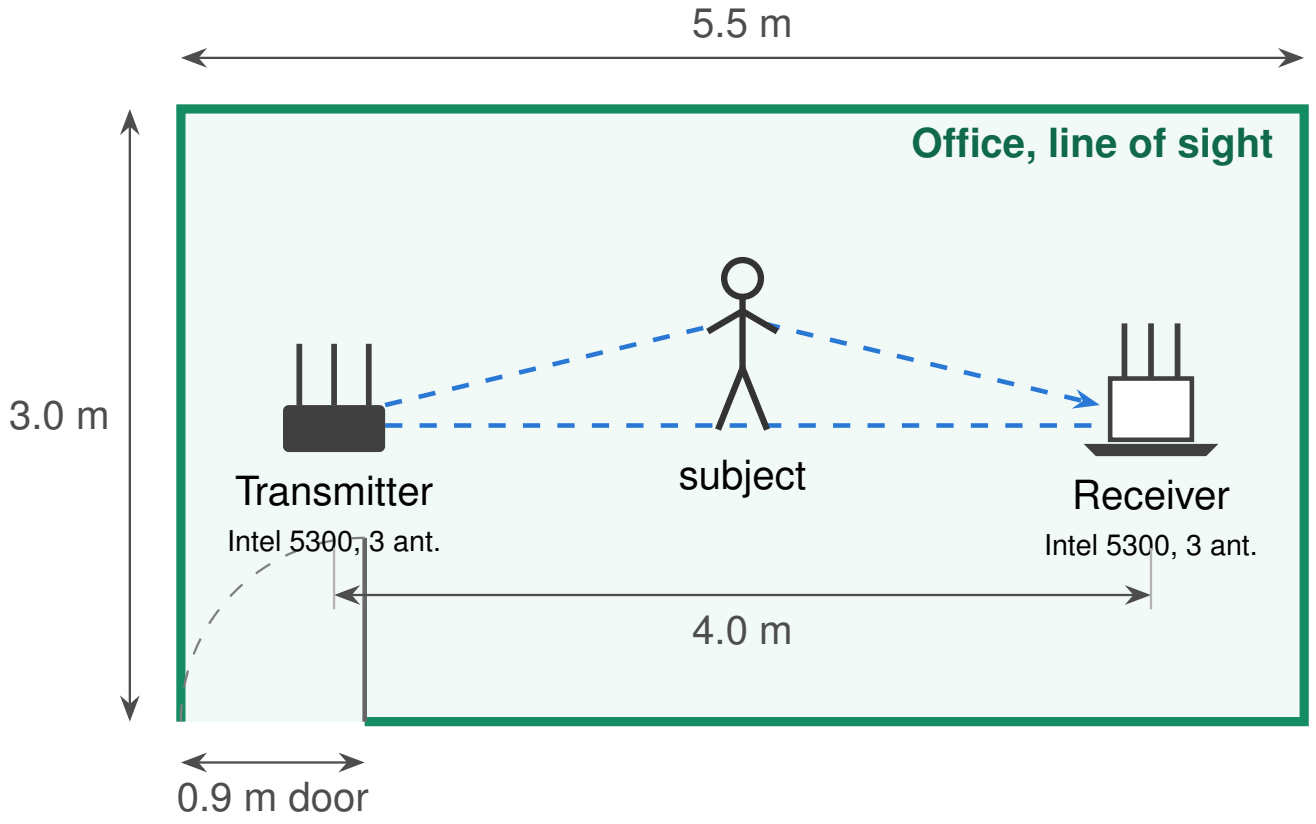
\begin{figure}[t]
\centering
\resizebox{\columnwidth}{!}{
\begin{tikzpicture}[x=1.25cm, y=1.25cm, font=\sffamily\scriptsize, >={Stealth[length=1.6mm]},
  dim/.style={<->, black!70}, sig/.style={kanblue, dashed, thick}]

\fill[kanaqua!6] (0,0) rectangle (5.5,3.0);
\draw[kanaqua!80!black, line width=1.6pt] (0.9,0) -- (5.5,0) -- (5.5,3.0) -- (0,3.0) -- (0,0);
\draw[black!60, thick] (0.9,0) -- (0.9,0.9);                       
\draw[black!50, dashed] (0,0) arc[start angle=180, end angle=90, radius=0.9];

\draw[sig] (1.0,1.45) -- (4.5,1.45);
\draw[sig] (1.0,1.55) -- (2.65,1.95);
\draw[sig, ->] (2.85,1.95) -- (4.5,1.55);

\fill[black!75, rounded corners=1pt] (0.5,1.32) rectangle (1.0,1.55);
\foreach \dx in {0.58,0.75,0.92}{\draw[black!75, line width=1pt] (\dx,1.55) -- (\dx,1.85);}
\node[below, align=center] at (0.75,1.3) {Transmitter\\ \tiny Intel 5300, 3 ant.};

\draw[black!75, fill=white, line width=0.8pt] (4.55,1.38) rectangle (4.95,1.68);
\fill[black!75] (4.48,1.30) -- (5.02,1.30) -- (5.08,1.36) -- (4.42,1.36) -- cycle;
\foreach \dx in {4.62,4.75,4.88}{\draw[black!75, line width=1pt] (\dx,1.68) -- (\dx,1.95);}
\node[below, align=center] at (4.75,1.28) {Receiver\\ \tiny Intel 5300, 3 ant.};

\begin{scope}[shift={(2.75,1.55)}, black!80, line width=1.1pt]
  \draw (0,0.62) circle (0.09);
  \draw (0,0.53) -- (0,0.18);
  \draw (-0.17,0.36) -- (0,0.46) -- (0.17,0.36);
  \draw (-0.12,-0.12) -- (0,0.18) -- (0.12,-0.12);
\end{scope}
\node[below] at (2.75,1.38) {subject};

\draw[dim] (0,3.25) -- node[above] {5.5 m} (5.5,3.25);
\draw[dim] (-0.25,0) -- node[left] {3.0 m} (-0.25,3.0);
\draw[dim] (0.75,0.62) -- node[below] {4.0 m} (4.75,0.62);
\draw[dim] (0,-0.2) -- node[below] {0.9 m door} (0.9,-0.2);
\draw[black!30] (0.75,0.85) -- (0.75,0.55) (4.75,0.85) -- (4.75,0.55);

\node[anchor=south east, kanaqua!60!black, font=\sffamily\scriptsize\bfseries] at (5.45,2.62) {Office, line of sight};
\end{tikzpicture}}
\caption{MINE lab data-collection environment: a $5.5\times3.0$\,m office with the transmitter and receiver (Intel 5300 NICs, three antennas each) 4.0\,m apart in line of sight. Adapted from~\cite{quy2025pacsi}.}
\label{fig:minelab}
\end{figure}

\textbf{MINE lab dataset}~\cite{quy2025pacsi} was collected by our team in a $5.5\times3.0$\,m office (LOS, Fig.~\ref{fig:minelab}) with Intel 5300 NICs using three antennas at both the transmitter and the receiver, placed 4.0\,m apart, giving $C=3\times3\times30=270$ streams. Five participants performed six activities (Table~\ref{tab:activities}): standing up; sitting down and squatting; raising and lowering the right hand; opening and closing the arms; kicking with the right leg; and kicking with the left leg. Samples are sliding windows of $T=1{,}000$ packets with a stride of 150 packets~\cite{quy2025pacsi}, so consecutive windows of the same recording share 85\% of their packets; the version used here contains 1{,}017 windows with roughly balanced classes (14.7--19.3\% each).

\begin{table}[t]
\centering
\caption{Dataset acquisition settings.}
\label{tab:datasets}
\setlength{\tabcolsep}{2.5pt}
\resizebox{\columnwidth}{!}{%
\begin{tabular}{@{}lccc@{}}
\toprule
 & MultiEnv & StanWiFi & MINE lab \\
\midrule
Environments & E1 office (LOS) & 1 room (LOS) & 1 office (LOS) \\
 & E2 hall (LOS) & & \\
 & E3 room/hall (NLOS) & & \\
Tx $\times$ Rx antennas & $1\times3$ & $1\times3$ & $3\times3$ \\
Tx--Rx distance & 3.7\,m & 3\,m & 4.0\,m \\
Subjects & 30 & 6 & 5 \\
Segmentation & per trial & sliding window & sliding window \\
Window / stride (packets) & 850 / -- & 2{,}000 / see text & 1{,}000 / 150 \\
Samples & $3\times3{,}000$ & 2{,}385 & 1{,}017 \\
Sample size $T\times C$ & $850\times90$ & $2000\times90$ & $1000\times270$ \\
Class share (min--max) & 6.7--40.0\% & 16.6--16.8\% & 14.7--19.3\% \\
\bottomrule
\end{tabular}}
\end{table}

\begin{table}[t]
\centering
\caption{Activity classes.}
\label{tab:activities}
\setlength{\tabcolsep}{3pt}
\begin{tabular}{@{}cll@{}}
\toprule
Class & MultiEnv~\cite{alsaify2020multienv} & MINE lab~\cite{quy2025pacsi} \\
\midrule
0 & No movement & Standing up \\
1 & Falling & Sitting down and squatting \\
2 & Sitting down / standing up & Raising/lowering the right hand \\
3 & Walking & Opening and closing the arms \\
4 & Turning & Kicking with the right leg \\
5 & Picking up an object & Kicking with the left leg \\
\midrule
\multicolumn{3}{@{}l@{}}{StanWiFi~\cite{yousefi2017survey}: fall, run, lie down, walk, sit down, stand up.} \\
\bottomrule
\end{tabular}
\end{table}

\textbf{Splits.} Table~\ref{tab:splits} lists the splits. For within-dataset experiments, each dataset---and each MultiEnv environment separately---is split once into 80\% training and 20\% validation data, stratified by class with a fixed seed (42). This random window-level split follows common practice for these datasets~\cite{quy2025pacsi}. To quantify its consequences for StanWiFi and MINE lab, we also use a \emph{recording-level} split. We reconstruct recordings by linking windows that share any packet, directly or through a chain of overlapping windows: this yields 212 recordings for MINE lab (1--14 windows each) and 477 for StanWiFi (2--10 windows each), and no recording contains more than one activity. A stratified group split (the first of five folds) keeps every recording on one side and gives the training and validation sizes in Table~\ref{tab:splits}, with no packet shared between them. Packet hashing detects windows of the same recording but not the same subject or session recorded twice; none of our splits is subject-independent, and we therefore describe MultiEnv and the recording-level splits as free of \emph{window overlap} rather than leak-free.

For cross-environment experiments on MultiEnv, a model is trained on the 80\% training part of one environment, its best epoch is selected on the remaining 20\% of the \emph{same} environment, and it is tested on the 20\% validation parts of the two \emph{other} environments, which are never used for training, model selection or normalization statistics. This yields six train$\rightarrow$test settings.

\begin{table}[t]
\centering
\caption{Preprocessing and data splits (number of samples).}
\label{tab:splits}
\setlength{\tabcolsep}{2.5pt}
\resizebox{\columnwidth}{!}{%
\begin{tabular}{@{}lccccc@{}}
\toprule
Setting & $p$ & $n_\text{in}$ & Train & Validation & Test \\
\midrule
MultiEnv, per env.\ (E1/E2/E3) & 10 & 7{,}650 & 2{,}400 & 600 & -- \\
StanWiFi, random & 20 & 9{,}000 & 1{,}908 & 477 & -- \\
StanWiFi, recording-level & 20 & 9{,}000 & 1{,}910 & 475 & -- \\
MINE lab, random & 20 & 13{,}500 & 813 & 204 & -- \\
MINE lab, recording-level & 20 & 13{,}500 & 806 & 211 & -- \\
MultiEnv cross-env.\ (E$_a\!\rightarrow$E$_b$) & 10 & 7{,}650 & 2{,}400 (E$_a$) & 600 (E$_a$) & 600 (E$_b$) \\
\bottomrule
\end{tabular}}
\end{table}

\section{Experimental Setup}\label{sec:setup}

\textbf{Training.} All models are implemented in PyTorch~\cite{paszke2019pytorch} and trained with identical settings: AdamW~\cite{loshchilov2017adamw} with learning rate $10^{-3}$ and weight decay $10^{-4}$, cosine learning-rate annealing~\cite{loshchilov2016sgdr} over 30 epochs, and batch size 64. To counter class imbalance we weight the cross-entropy loss by inverse class frequency. The time pooling factor $p$ (Table~\ref{tab:splits}) was chosen so that the largest models fit comfortably in GPU memory. Hyperparameters of each basis are those listed in Section~\ref{sec:variants} and were not tuned per dataset. Splits use scikit-learn~\cite{pedregosa2011sklearn}. Experiments ran on a single NVIDIA GeForce RTX 3060 (12\,GB).

\textbf{Models.} We train the ten KAN variants, their basis-only and basis+BN versions, and the four baselines of Section~\ref{sec:controlled}. The ablation versions are trained with the cross-environment protocol on MultiEnv, which yields on the same splits both their same-environment validation accuracy and their cross-environment test accuracy.

\textbf{Target-environment normalization.} In cross-environment experiments we re-evaluate every saved model, without retraining, under three normalizations of the test environment: \emph{source}, the z-score statistics of the training environment (the default protocol); \emph{target}, statistics computed on the unlabeled 80\% part of the target environment; and \emph{AdaBN}~\cite{li2016adabn}, target statistics plus BatchNorm statistics re-estimated on the same unlabeled data. AdaBN changes only models that contain BatchNorm. The 20\% test part of the target environment and its labels are never used.

\textbf{Metrics.} After each epoch we compute validation accuracy and macro-averaged F1 score and report the epoch with the highest validation accuracy, together with the number of trainable parameters and total training time for 30 epochs. In cross-environment experiments, test accuracy and macro-F1 are reported at the epoch selected on the training environment.

\section{Results and Discussion}\label{sec:results}

\begin{table*}[t]
\centering
\caption{Within-dataset validation results (\%, best epoch, one split and one seed). MultiEnv: accuracy per environment, their mean, and mean macro-F1. Best KAN per column in bold. $^\dagger$StanWiFi and MINE lab use random window-level splits whose validation windows overlap training windows; Table~\ref{tab:grouped} gives recording-level results.}
\label{tab:main}
\begin{tabular}{@{}l ccccc c cc c cc@{}}
\toprule
 & \multicolumn{5}{c}{MultiEnv (no window overlap)} & & \multicolumn{2}{c}{MINE lab$^\dagger$} & & \multicolumn{2}{c}{StanWiFi$^\dagger$} \\
\cmidrule{2-6}\cmidrule{8-9}\cmidrule{11-12}
Model & E1 & E2 & E3 & Mean acc. & Mean F1 & & Acc. & F1 & & Acc. & F1 \\
\midrule
EfficientKAN & 94.33 & 93.33 & 89.83 & 92.50 & 91.58 & & 83.33 & 82.67 & & 99.79 & 99.79 \\
FastKAN      & 93.50 & 93.00 & 90.33 & 92.28 & 91.17 & & 79.90 & 79.33 & & 100.00 & 100.00 \\
FasterKAN    & 95.00 & \textbf{94.17} & 90.83 & 93.33 & 92.19 & & 85.29 & 84.67 & & 100.00 & 100.00 \\
BSRBF-KAN    & 93.50 & 93.83 & 89.67 & 92.33 & 90.94 & & 84.80 & 84.09 & & 100.00 & 100.00 \\
ChebyKAN     & 93.67 & 90.83 & 88.67 & 91.06 & 89.99 & & 69.12 & 68.05 & & 99.37 & 99.37 \\
JacobiKAN    & 93.50 & 90.67 & 90.00 & 91.39 & 90.69 & & 83.82 & 83.19 & & 99.79 & 99.79 \\
FourierKAN   & 93.00 & 90.83 & 87.00 & 90.28 & 88.84 & & 69.12 & 67.39 & & 100.00 & 100.00 \\
WavKAN       & \textbf{95.33} & 93.17 & \textbf{92.33} & \textbf{93.61} & \textbf{92.37} & & \textbf{86.76} & \textbf{86.52} & & 100.00 & 100.00 \\
ReLU-KAN     & 92.17 & 92.67 & 92.17 & 92.33 & 91.13 & & 86.27 & 85.91 & & 99.58 & 99.58 \\
RationalKAN  & 91.33 & 91.50 & 91.33 & 91.39 & 89.72 & & 80.39 & 79.96 & & 99.37 & 99.37 \\
\midrule
MLP (small)  & 90.50 & 90.17 & 87.67 & 89.44 & 87.13 & & 84.31 & 83.87 & & 98.11 & 98.11 \\
MLP (param.-matched) & 92.00 & 92.83 & 91.33 & 92.06 & 90.37 & & 90.69 & 90.49 & & 99.16 & 99.16 \\
1D CNN       & 98.67 & 95.17 & 96.17 & 96.67 & 96.38 & & 100.00 & 100.00 & & 100.00 & 100.00 \\
BiLSTM       & 90.33 & 82.83 & 77.33 & 83.50 & 84.27 & & 94.61 & 94.53 & & 100.00 & 100.00 \\
\bottomrule
\end{tabular}
\end{table*}

\subsection{Within-Dataset Comparison}
\begin{figure*}[t]
\centering
\includegraphics[width=0.85\textwidth]{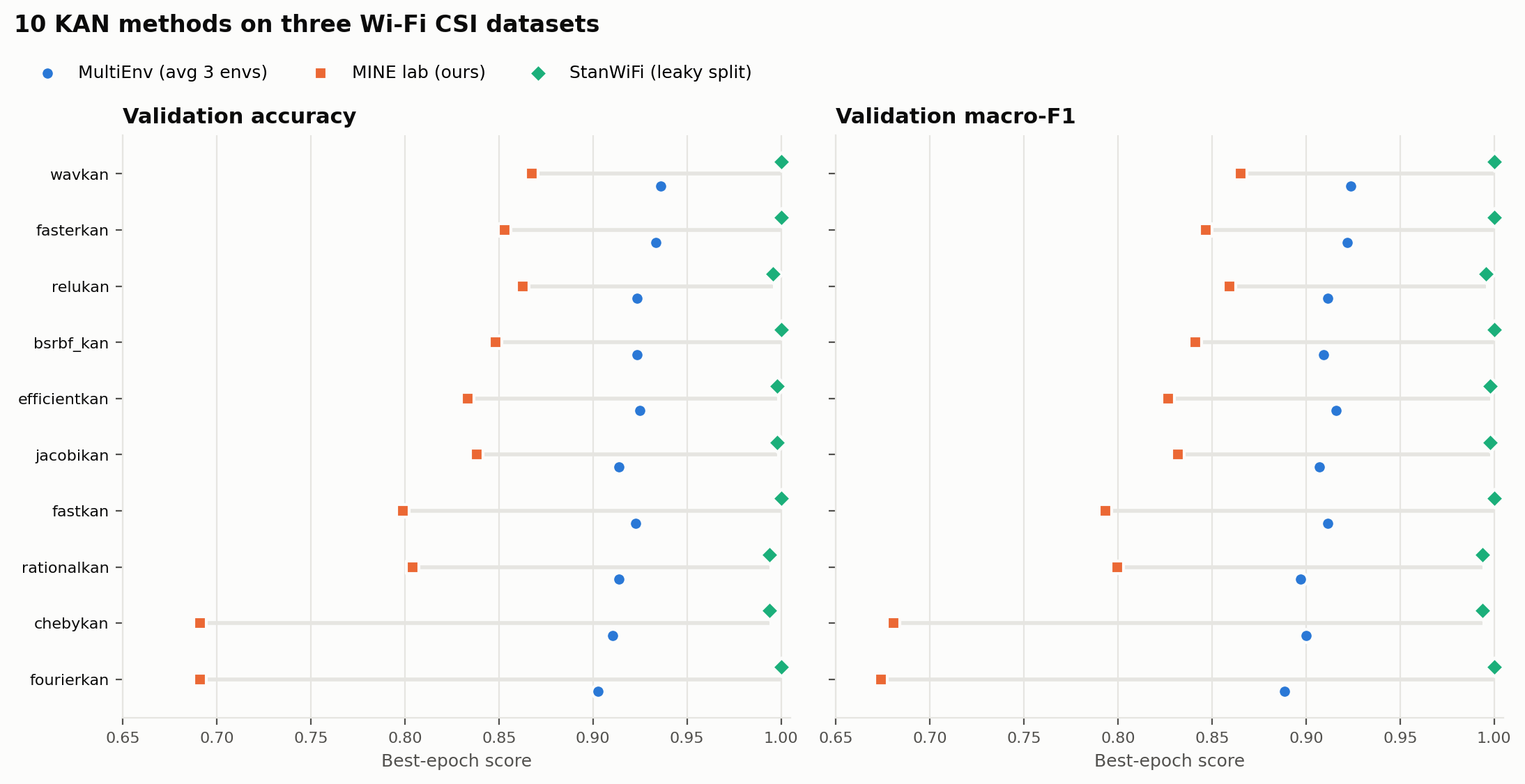}
\caption{Validation accuracy (left) and macro-F1 (right) of the ten KANs on the three datasets (MultiEnv: mean over E1--E3). MINE lab and StanWiFi use the random window-level split (Section~\ref{sec:leak}).}
\label{fig:scores}
\end{figure*}

\begin{figure}[t]
\centering
\includegraphics[width=\columnwidth]{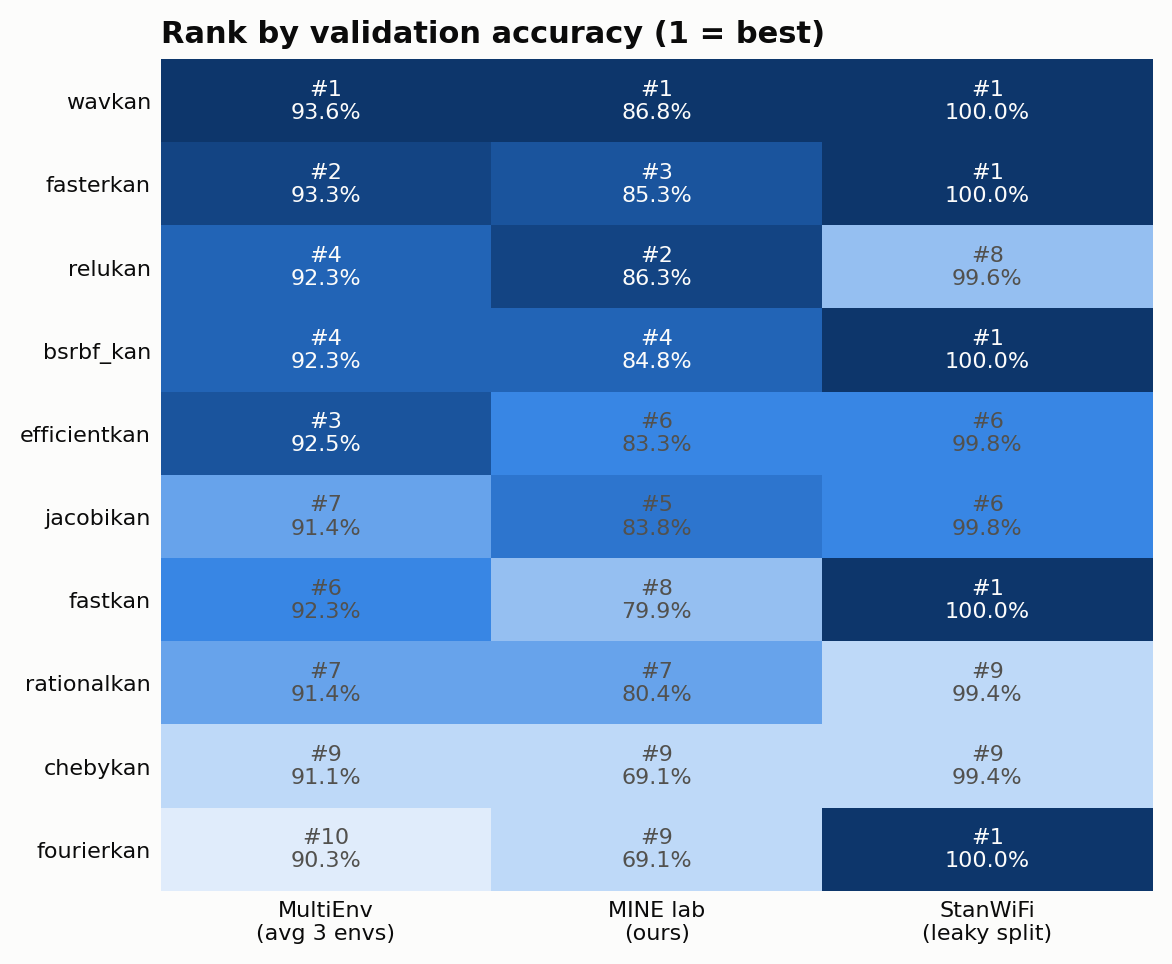}
\caption{Rank of each KAN by validation accuracy (1 = best) on each dataset, with accuracy in each cell. Rows are sorted by mean rank over MultiEnv and MINE lab.}
\label{fig:ranks}
\end{figure}

Table~\ref{tab:main} and Figs.~\ref{fig:scores}--\ref{fig:ranks} report within-dataset results. On MultiEnv all ten KANs reach a mean accuracy between 90.3\% and 93.6\% over the three environments; WavKAN is best (93.61\%), followed by FasterKAN (93.33\%) and EfficientKAN (92.50\%). The NLOS environment E3 is the hardest: it yields the lowest or tied-lowest accuracy for every model, and the largest drops occur for FourierKAN (87.00\%) and ChebyKAN (88.67\%). ReLU-KAN and RationalKAN are the most consistent across environments (spread $\leq$0.5 points), although their mean accuracy is mid-table.

On MINE lab the choice of basis matters far more: accuracy ranges from 69.1\% to 86.8\%, a spread of 17.6 points compared with 3.3 points for the MultiEnv mean. WavKAN is again best (86.76\%), followed by ReLU-KAN (86.27\%) and FasterKAN (85.29\%), whereas ChebyKAN and FourierKAN fall to 69.1\%. On StanWiFi all models score 99.4--100\% under the random split, so their ranks are decided by one to three validation windows; we therefore exclude StanWiFi from rankings and averages. Over the two other datasets, WavKAN has the highest accuracy on both, FasterKAN and ReLU-KAN follow (89.3\% mean accuracy each), and ChebyKAN and FourierKAN rank last on both (Fig.~\ref{fig:ranks}). Macro-F1 closely tracks accuracy for all models. These rankings come from one split and one seed: differences of one to two points between the leading KANs are within the uncertainty of the estimate (Section~\ref{sec:limits}), and the ablation in Section~\ref{sec:ablation} shows that WavKAN's lead is not caused by its basis. We therefore do not claim that any variant is significantly better than the others.

Compared with specialized architectures, KANs on flattened amplitude lag behind: PA-CSI~\cite{quy2025pacsi}, which also uses phase, multi-scale convolutions and attention, reports 99.47\%, 98.43\% and 98.78\% on E1--E3, and THAT~\cite{li2021that} 98.95\%, 97.39\% and 97.56\%, versus 95.33\%, 94.17\% and 92.33\% for the best KAN here. These numbers come from different preprocessing and splits and are not strictly comparable. Our own 1D CNN, trained with exactly the same pipeline, reaches 98.67\%, 95.17\% and 96.17\%, which indicates that most of the gap is due to convolutional feature extraction over time rather than to the type of classifier.

\subsection{Comparison with Baselines}
The comparison with MLPs depends on model size. On MultiEnv every KAN outperforms the small MLP (89.44\% mean accuracy) by 0.8 to 4.2 points, but this MLP has 4--10$\times$ fewer parameters (Table~\ref{tab:cost}). On MINE lab the small MLP reaches 84.31\% and beats six of the ten KANs; only WavKAN, ReLU-KAN, FasterKAN and BSRBF-KAN are better, by 0.5 to 2.5 points. The parameter-matched MLP closes the gap: on MultiEnv it reaches 92.06\%, above four KANs and at most 1.6 points below the other six, and on MINE lab it is more accurate than every KAN (90.69\%). In line with Yu et al.~\cite{yu2024kanormlp}, we find no consistent advantage of KANs over MLPs of the same size on this task.

The 1D CNN is the most accurate model on every dataset, with 96.67\% mean accuracy on MultiEnv, although it has 15--37$\times$ fewer parameters than the KANs. The BiLSTM is weaker on MultiEnv (83.50\%, only 77.33\% in E3) but strong on MINE lab (94.61\%). Models that exploit the temporal structure of CSI thus outperform all classifiers that operate on the flattened input, KAN or MLP.

\subsection{Model Size and Training Cost}
\begin{figure*}[t]
\centering
\includegraphics[width=\textwidth]{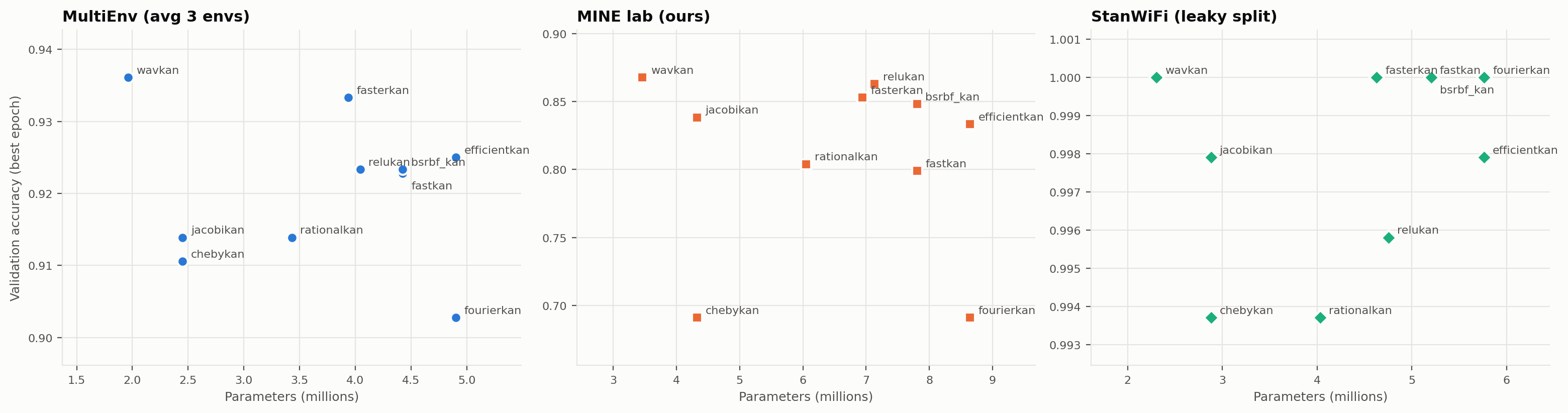}
\caption{Validation accuracy versus number of parameters on each dataset (MultiEnv: mean over E1--E3).}
\label{fig:efficiency}
\end{figure*}

Table~\ref{tab:cost} and Fig.~\ref{fig:efficiency} relate accuracy to model size and training time. Among the KANs, WavKAN has the fewest parameters on every dataset (1.96\,M, 3.46\,M and 2.31\,M), because it learns only three coefficients per edge (weight, scale, translation) plus a residual weight, whereas spline, RBF and Fourier variants learn 8--10. This compactness holds only relative to other KANs: WavKAN is still 4$\times$ larger than the small MLP and 15$\times$ larger than the CNN, and it is the slowest model to train (35--52\,s for 30 epochs), because its implementation materializes a tensor of size batch$\,\times\,d_\text{out}\times d_\text{in}$. FasterKAN offers the best accuracy--time trade-off among the KANs (93.33\% on MultiEnv in 5.9\,s per environment). Parameter count alone does not predict accuracy: FourierKAN, together with EfficientKAN the largest model, ranks last on MultiEnv and ties for last on MINE lab. Parameter-reduced KAN layers~\cite{ta2025prkan} are a possible way to close the size gap to MLPs and CNNs; we did not evaluate them here.

\begin{table}[t]
\centering
\caption{Trainable parameters (millions) and total training time for 30 epochs (seconds; MultiEnv: mean per environment). The input size, and hence the parameter count, differs per dataset.}
\label{tab:cost}
\setlength{\tabcolsep}{3pt}
\begin{tabular}{@{}l ccc c ccc@{}}
\toprule
 & \multicolumn{3}{c}{Parameters (M)} & & \multicolumn{3}{c}{Time (s)} \\
\cmidrule{2-4}\cmidrule{6-8}
Model & ME & MINE & Stan & & ME & MINE & Stan \\
\midrule
EfficientKAN & 4.90 & 8.64 & 5.76 & & 9.7 & 9.8 & 8.3 \\
FastKAN      & 4.43 & 7.81 & 5.21 & & 6.6 & 6.6 & 5.5 \\
FasterKAN    & 3.94 & 6.94 & 4.63 & & 5.9 & 6.9 & 5.1 \\
BSRBF-KAN    & 4.43 & 7.81 & 5.21 & & 16.0 & 17.7 & 14.1 \\
ChebyKAN     & 2.45 & 4.32 & 2.88 & & 4.9 & 4.1 & 4.2 \\
JacobiKAN    & 2.45 & 4.32 & 2.88 & & 6.3 & 5.5 & 5.0 \\
FourierKAN   & 4.90 & 8.64 & 5.76 & & 8.0 & 8.6 & 7.2 \\
WavKAN       & 1.96 & 3.46 & 2.31 & & 38.0 & 51.5 & 35.0 \\
ReLU-KAN     & 4.04 & 7.13 & 4.76 & & 7.1 & 9.1 & 6.1 \\
RationalKAN  & 3.43 & 6.05 & 4.03 & & 23.9 & 19.8 & 20.9 \\
\midrule
MLP (small)  & 0.49 & 0.86 & 0.58 & & 3.5 & 1.7 & 3.0 \\
MLP (matched) & 3.92 & 6.92 & 4.61 & & 4.5 & 3.7 & 3.8 \\
1D CNN       & 0.13 & 0.21 & 0.13 & & 6.0 & 2.3 & 4.7 \\
BiLSTM       & 0.08 & 0.17 & 0.08 & & 4.7 & 1.8 & 3.7 \\
\bottomrule
\end{tabular}
\end{table}

\subsection{Training Dynamics}
\begin{figure*}[t]
\centering
\includegraphics[width=\textwidth]{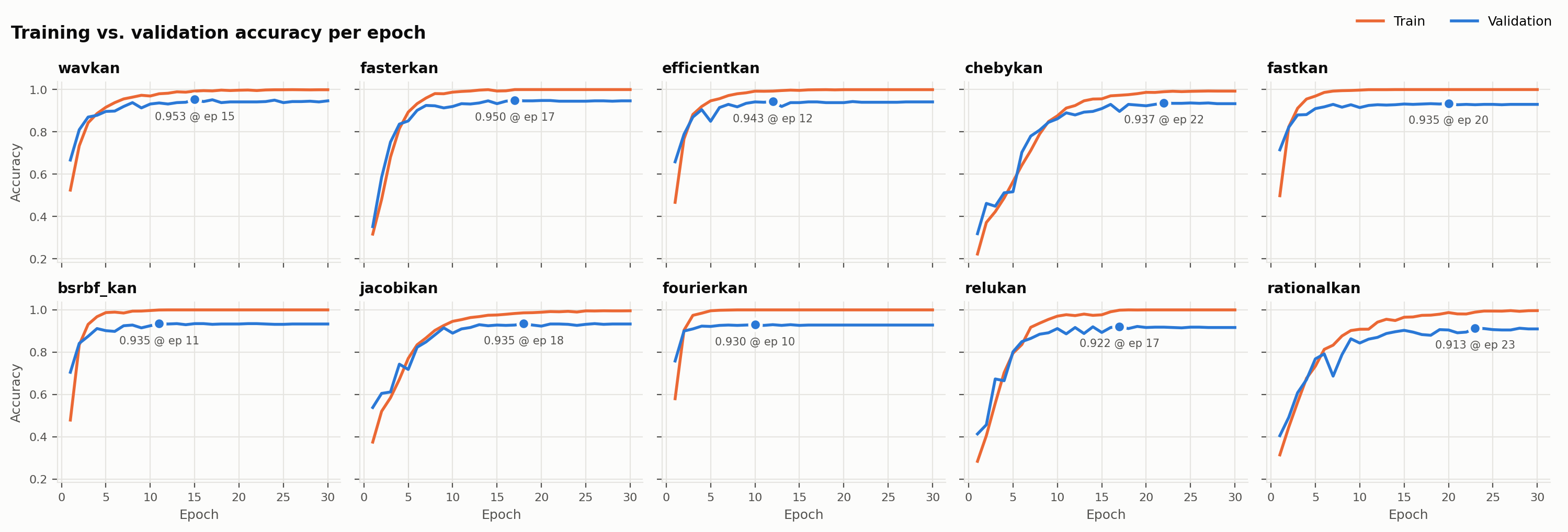}\\[1pt]
\small (a) MultiEnv E1\\[3pt]
\includegraphics[width=\textwidth]{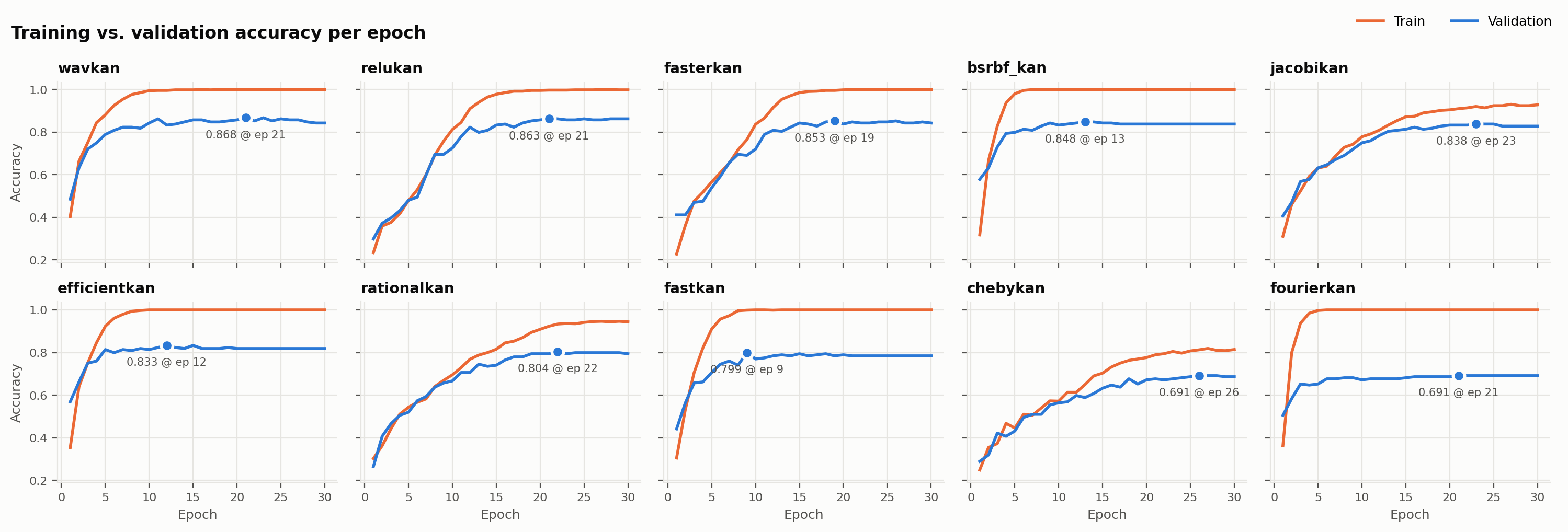}\\[1pt]
\small (b) MINE lab
\caption{Training (orange) and validation (blue) accuracy per epoch; the dot marks the best validation epoch. Panels are sorted by best validation accuracy.}
\label{fig:curves}
\end{figure*}

Fig.~\ref{fig:curves} shows training and validation accuracy per epoch on MultiEnv E1 and MINE lab. Most variants fit the training set almost perfectly (training accuracy $\geq$99.6\% at epoch 30) while validation accuracy plateaus within 10--20 epochs, so the models are limited by generalization rather than capacity. On MINE lab three variants did not fit the training data within 30 epochs: ChebyKAN (81.4\% final training accuracy), JacobiKAN (92.8\%) and RationalKAN (94.4\%); ChebyKAN's validation accuracy is still rising at epoch 30, so at least this model would likely benefit from longer training. FourierKAN shows the opposite pattern: it reaches 100\% training accuracy within five epochs while validation accuracy stalls at about 69\%, indicating strong overfitting.

\subsection{Per-Class Analysis}
\begin{figure*}[t]
\centering
\includegraphics[width=\textwidth]{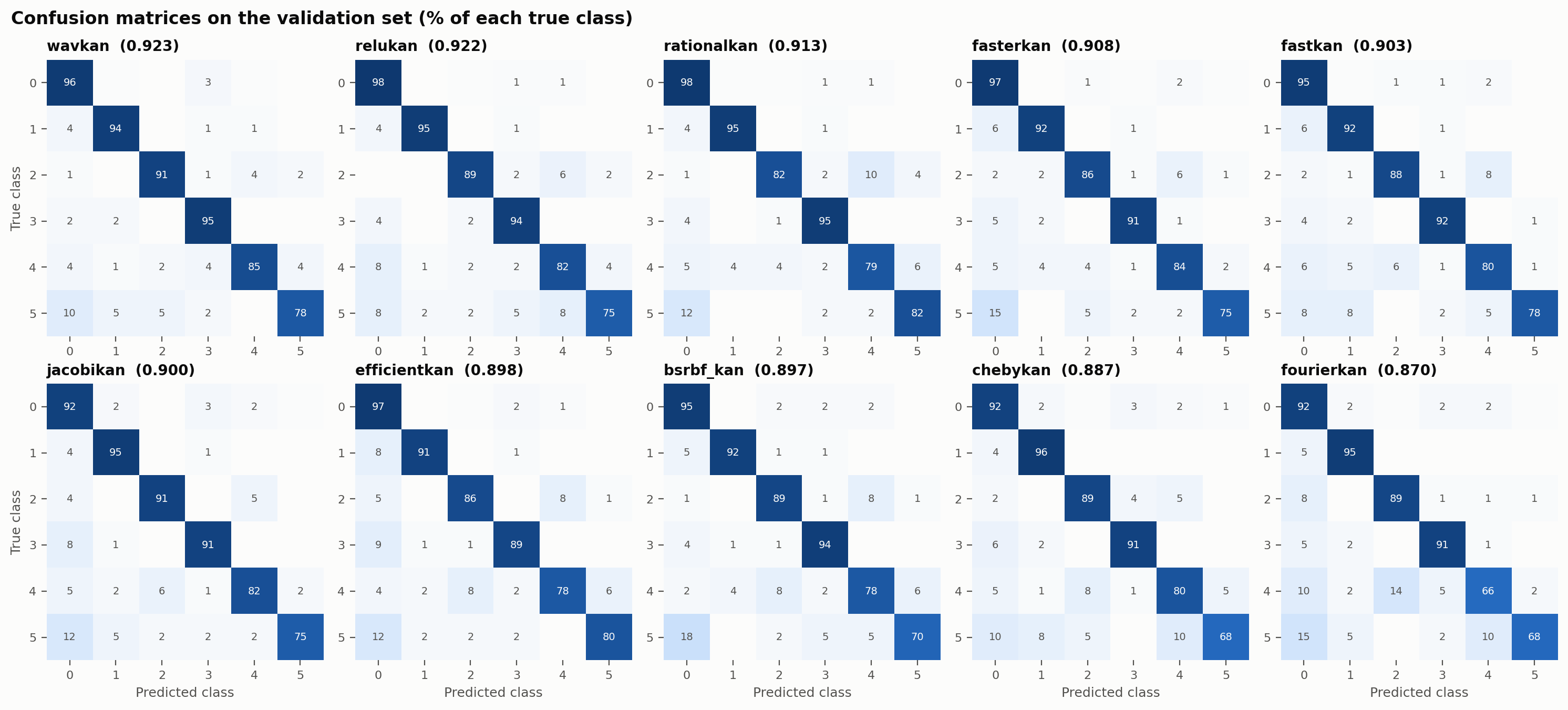}\\[1pt]
\small (a) MultiEnv E3 (NLOS). Classes: 0 no movement, 1 falling, 2 sitting down/standing up, 3 walking, 4 turning, 5 picking up.\\[3pt]
\includegraphics[width=\textwidth]{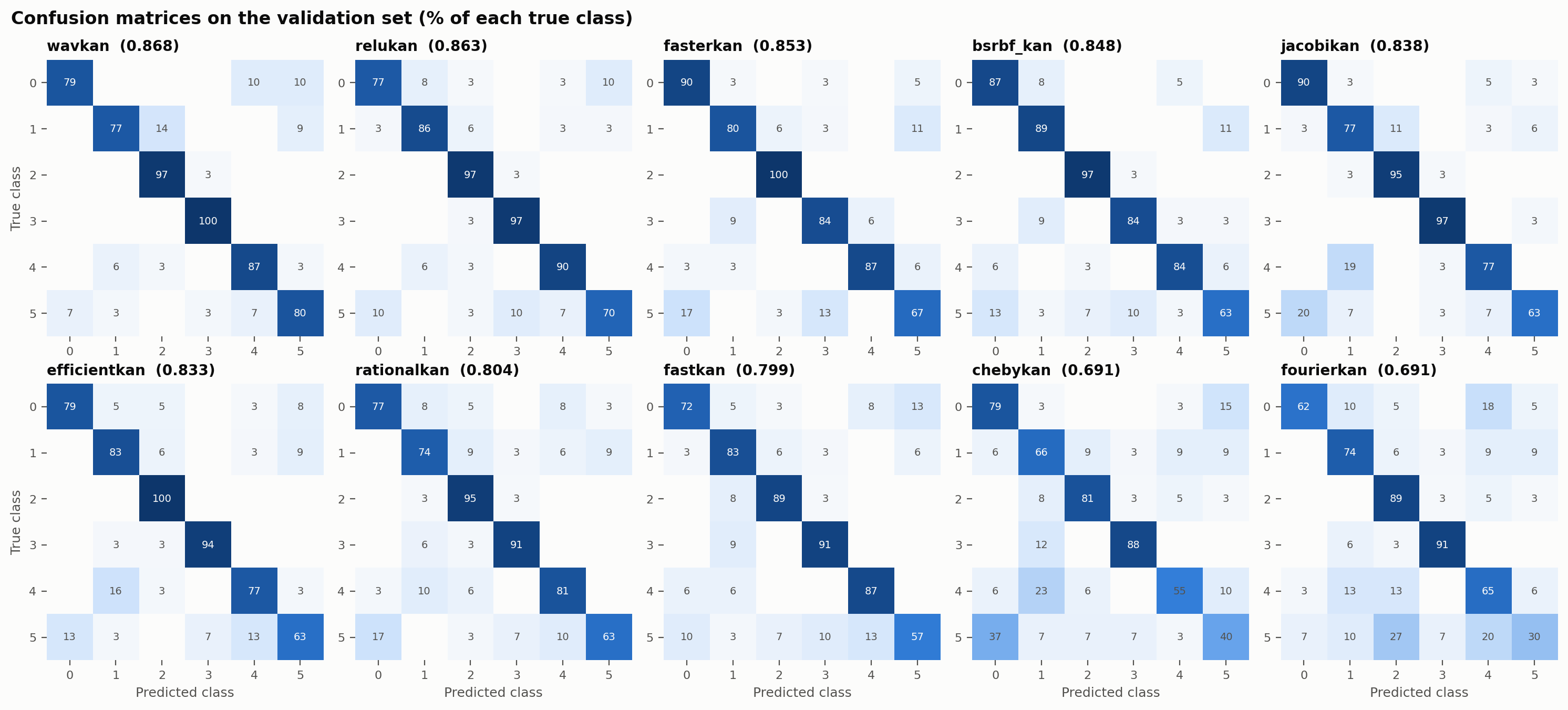}\\[1pt]
\small (b) MINE lab
\caption{Row-normalized confusion matrices on the validation sets (\% of each true class). Panel titles give validation accuracy.}
\label{fig:confusion}
\end{figure*}

Fig.~\ref{fig:confusion} shows row-normalized confusion matrices for the hardest MultiEnv environment (E3, NLOS) and for MINE lab. In E3, \emph{turning} (class~4) is the hardest activity for every model (66--85\% recall), confused mainly with \emph{sitting down/standing up} and \emph{no movement}, and \emph{picking up an object} (class~5, the rarest class) is often predicted as \emph{no movement} (8--18\%). Both confusions pair a short, low-amplitude movement with a class of similar body motion, which is plausibly harder to see through the wooden wall. In E1 the same pattern is weaker: turning reaches 76--90\% recall and falling is occasionally predicted as no movement (up to 10\%). On MINE lab, \emph{kicking with the left leg} (class~5) is most often mistaken for \emph{standing up} (class~0; 10--20\% for most models and 37\% for ChebyKAN); WavKAN keeps its recall at 80\%, whereas FourierKAN and ChebyKAN fall to 30\% and 40\%, which explains most of their accuracy deficit.

\subsection{Window Overlap and Its Effect on Accuracy}\label{sec:leak}
We distinguish two quantities: how much of each validation window was seen during training, which we measure directly, and how much this inflates accuracy, which we estimate by retraining with recording-level splits.

\textbf{Measured overlap.} We hash every packet (one row of $C$ amplitudes) of every training window and count, for each validation window, the fraction of its packets that occur in some training window. Table~\ref{tab:leak} shows the result for the random split. In MultiEnv, whose samples are separate trials, no validation sample shares a single packet with the training set. In StanWiFi and MINE lab, almost every validation window overlaps the training set, and on average 91.5\% and 86.8\% of a validation window's packets also occur in training windows. For MINE lab this matches the windowing: with a stride of 150 packets, a 1{,}000-packet window shares 85\% of its packets with each neighbour, and a random 80/20 split almost always places a neighbour in the training set. Under the recording-level split the overlap is zero for both datasets.

\textbf{Effect on accuracy.} Table~\ref{tab:grouped} compares the two splits. On StanWiFi the recording-level split removes the saturation: KAN accuracy drops by 3.2--6.1 points to 93.9--96.2\%, the baselines drop by 1.1--4.4 points, and the 1D CNN (98.9\%) and the BiLSTM (97.1\%) remain ahead of all KANs. On MINE lab, despite the large measured overlap, there is no consistent effect: accuracy changes by $-6.7$ to $+5.2$ points depending on the model, and six of the ten KANs score higher under the recording-level split. The two validation sets differ in size and class composition, and with about 210 validation windows one window corresponds to 0.5 points, so these changes are within the noise of a single split. Measured window overlap is therefore not the same as an accuracy bias: it inflated StanWiFi scores clearly but did not measurably inflate MINE lab scores. Under the recording-level split on MINE lab, all four baselines (91.0--96.2\%) are more accurate than every KAN (65.4--89.6\%).

\begin{table}[t]
\centering
\caption{Overlap between validation and training samples: share of validation samples with at least one / 50\% / 90\% of their packets present in a training sample, and mean fraction of packets present.}
\label{tab:leak}
\setlength{\tabcolsep}{3pt}
\resizebox{\columnwidth}{!}{%
\begin{tabular}{@{}lccccc@{}}
\toprule
Dataset (split) & Val.\ samples & $\geq$1 pkt & $\geq$50\% & $\geq$90\% & Mean \\
\midrule
MultiEnv E1/E2/E3 (random) & 600 each & 0.0 & 0.0 & 0.0 & 0.0 \\
MINE lab (random) & 204 & 99.5 & 98.0 & 48.0 & 86.8 \\
StanWiFi (random) & 477 & 100.0 & 96.6 & 80.7 & 91.5 \\
MINE lab (recording-level) & 211 & 0.0 & 0.0 & 0.0 & 0.0 \\
StanWiFi (recording-level) & 475 & 0.0 & 0.0 & 0.0 & 0.0 \\
\bottomrule
\end{tabular}}
\end{table}

\begin{table}[t]
\centering
\caption{Validation accuracy (\%) under the random window-level split and the recording-level split.}
\label{tab:grouped}
\setlength{\tabcolsep}{3pt}
\begin{tabular}{@{}l cc c cc@{}}
\toprule
 & \multicolumn{2}{c}{MINE lab} & & \multicolumn{2}{c}{StanWiFi} \\
\cmidrule{2-3}\cmidrule{5-6}
Model & Random & Recording & & Random & Recording \\
\midrule
EfficientKAN & 83.3 & 86.3 & & 99.8 & 94.5 \\
FastKAN      & 79.9 & 83.9 & & 100.0 & 93.9 \\
FasterKAN    & 85.3 & 84.8 & & 100.0 & 95.6 \\
BSRBF-KAN    & 84.8 & 79.6 & & 100.0 & 96.0 \\
ChebyKAN     & 69.1 & 65.4 & & 99.4 & 94.7 \\
JacobiKAN    & 83.8 & 83.9 & & 99.8 & 95.4 \\
FourierKAN   & 69.1 & 70.1 & & 100.0 & 94.9 \\
WavKAN       & 86.8 & 89.6 & & 100.0 & 96.0 \\
ReLU-KAN     & 86.3 & 87.2 & & 99.6 & 95.8 \\
RationalKAN  & 80.4 & 82.9 & & 99.4 & 96.2 \\
\midrule
MLP (small)  & 84.3 & 91.0 & & 98.1 & 94.9 \\
MLP (matched) & 90.7 & 93.4 & & 99.2 & 94.7 \\
1D CNN       & 100.0 & \textbf{96.2} & & 100.0 & \textbf{98.9} \\
BiLSTM       & 94.6 & 93.8 & & 100.0 & 97.1 \\
\bottomrule
\end{tabular}
\end{table}

\subsection{Cross-Environment Generalization}\label{sec:cross}
\begin{figure*}[t]
\centering
\includegraphics[width=0.85\textwidth]{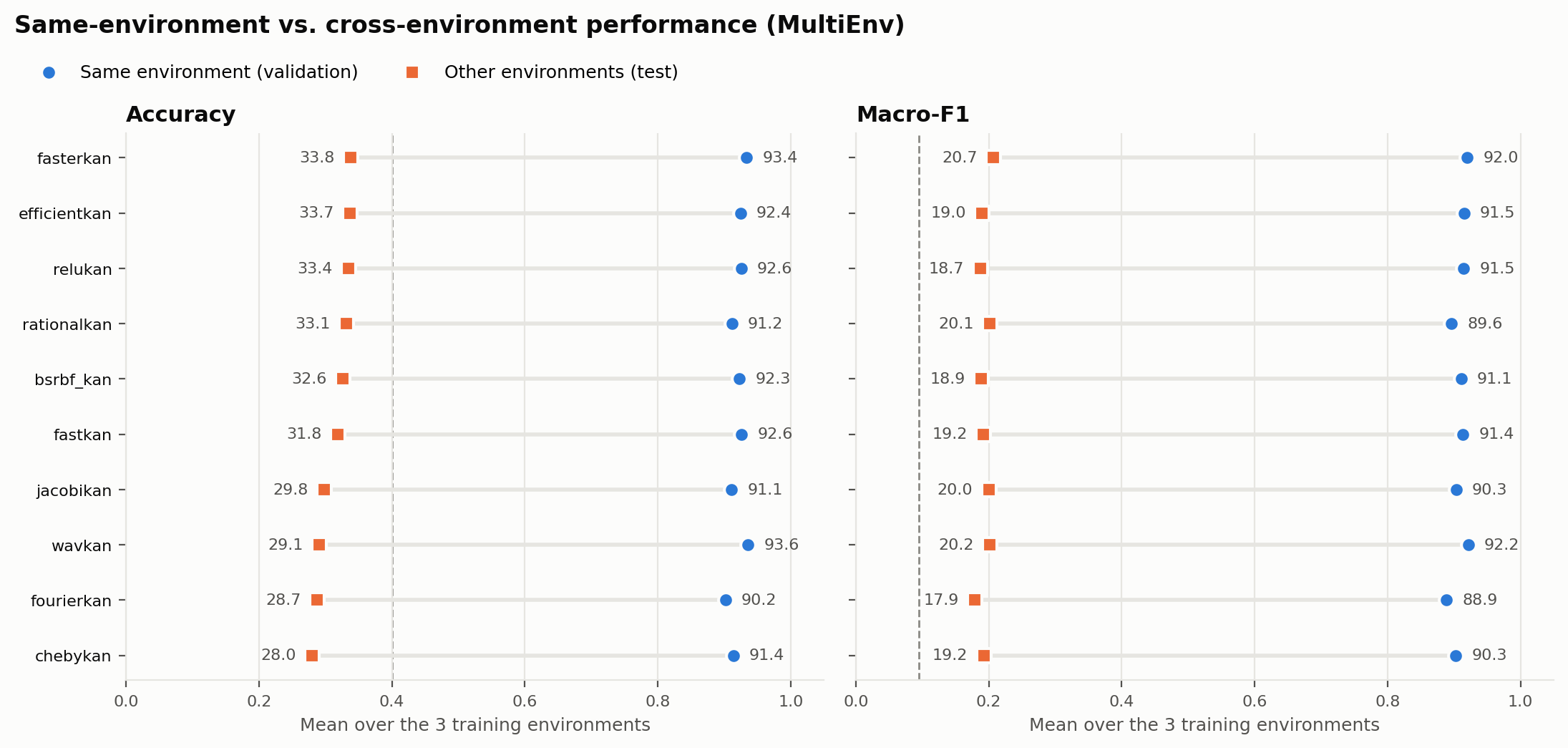}
\caption{Same-environment validation versus cross-environment test performance on MultiEnv, mean over the three training environments. Dashed line: always predicting \emph{no movement}.}
\label{fig:samecross}
\end{figure*}

\begin{figure*}[t]
\centering
\includegraphics[width=\textwidth]{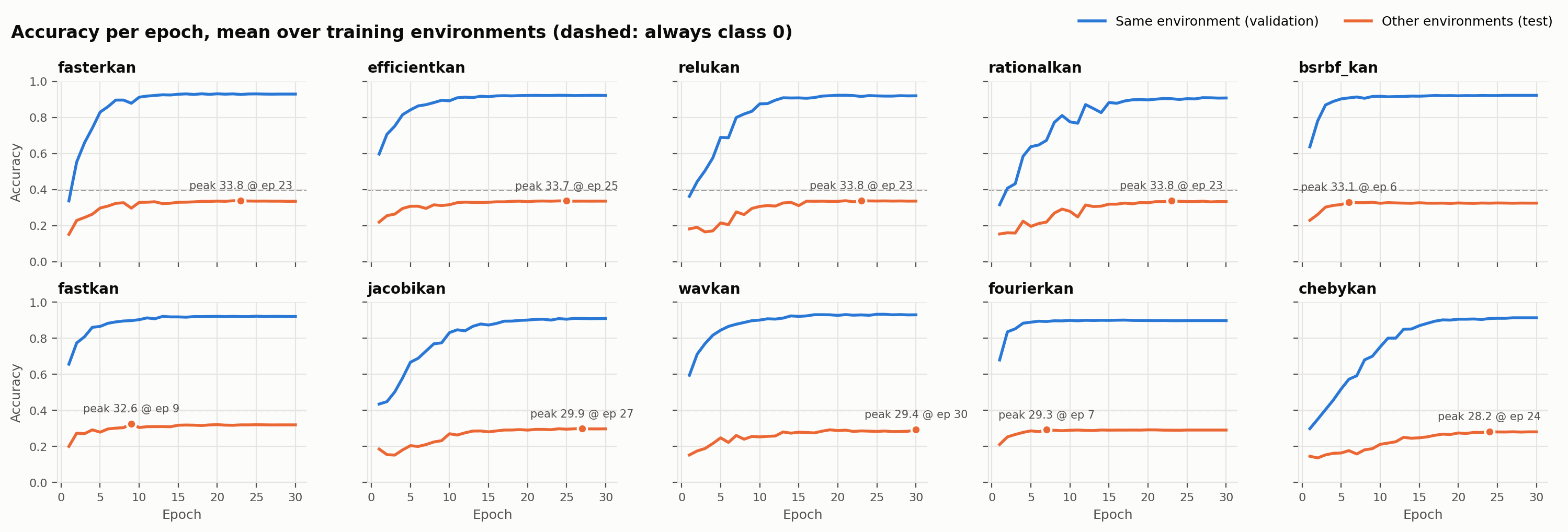}
\caption{Same-environment (blue) and cross-environment (orange) accuracy per epoch on MultiEnv, mean over the three training environments. Dashed line: always predicting \emph{no movement}.}
\label{fig:crosscurves}
\end{figure*}

Table~\ref{tab:cross} and Figs.~\ref{fig:samecross}--\ref{fig:crosscurves} report the cross-environment experiments on MultiEnv. The conclusions of this section concern the tested models, the flattened-amplitude preprocessing and this protocol; they do not necessarily extend to KANs in general.

Every model degrades sharply when tested in an environment it was not trained in. Mean accuracy over the six settings is 28.0--33.8\% for the KANs, compared with 90.2--93.6\% in the training environment. Since \emph{no movement} makes up 40\% of each environment, always predicting it would already reach 40\% accuracy; the mean accuracy of every KAN stays below this level, and their macro-F1 of 17.9--20.7\% is only modestly above the 9.5\% of that trivial predictor. The baselines span a wider range: the BiLSTM transfers worst (25.2\%), the small and parameter-matched MLPs reach 37.4\% and 39.9\%, and the 1D CNN transfers best (44.6\% accuracy, 31.1\% macro-F1). Transfer is asymmetric: training on the NLOS environment E3 and testing on E1 is the best setting for every KAN (37.3--44.2\%), whereas no KAN exceeds 31.2\% for E1$\rightarrow$E2. Fig.~\ref{fig:crosscurves} shows that cross-environment accuracy flattens within the first ten epochs for most KANs while same-environment accuracy keeps improving, so earlier stopping would not close the gap.

Among the published KANs, FasterKAN (33.8\%), EfficientKAN (33.7\%), ReLU-KAN (33.4\%) and RationalKAN (33.1\%) transfer best and WavKAN transfers poorly (29.1\%). The ablation in Section~\ref{sec:ablation} shows that this is not a property of the wavelet basis: without BatchNorm and residual branch, WavKAN transfers best of all bases.

\textbf{Target-environment normalization.} Table~\ref{tab:adapt} reports the same saved models evaluated with target-environment statistics and AdaBN. Normalizing with the statistics of the unlabeled target environment improves every KAN, by 0.5 to 4.9 points (ReLU-KAN reaches 37.1\%), but no KAN reaches the 40\% majority-class rate. AdaBN changes only models with BatchNorm: it lowers WavKAN from 32.1\% to 29.4\%, whereas it raises the CNN from 48.2\% to 51.8\%, the only model clearly above the majority-class rate. Target normalization therefore helps, but within the tested set it does not change the conclusion that no KAN basis generalizes across these rooms; models with convolutional features benefit more from it. Domain adaptation~\cite{jiang2018ei} and domain-independent representations~\cite{zheng2019widar3}, such as the static--dynamic CSI decomposition of SD$^2$A-Net~\cite{quy2026sd2anet}, remain necessary for deployment in unseen rooms.

\begin{table}[t]
\centering
\caption{Cross-environment accuracy and macro-F1 (\%, mean over the six settings) of the saved models under three normalizations of the target environment: training-environment statistics (Src), unlabeled target statistics (Tgt), and Tgt + AdaBN.}
\label{tab:adapt}
\setlength{\tabcolsep}{3pt}
\begin{tabular}{@{}l ccc c ccc@{}}
\toprule
 & \multicolumn{3}{c}{Accuracy} & & \multicolumn{3}{c}{Macro-F1} \\
\cmidrule{2-4}\cmidrule{6-8}
Model & Src & Tgt & AdaBN & & Src & Tgt & AdaBN \\
\midrule
EfficientKAN & 33.7 & 34.5 & 34.5 & & 19.0 & 20.1 & 20.1 \\
FastKAN      & 31.8 & 33.7 & 33.7 & & 19.2 & 21.1 & 21.1 \\
FasterKAN    & 33.8 & 35.4 & 35.4 & & 20.7 & 22.1 & 22.1 \\
BSRBF-KAN    & 32.6 & 34.1 & 34.1 & & 18.9 & 20.8 & 20.8 \\
ChebyKAN     & 28.0 & 32.6 & 32.6 & & 19.2 & 21.2 & 21.2 \\
JacobiKAN    & 29.8 & 34.7 & 34.7 & & 20.0 & 23.7 & 23.7 \\
FourierKAN   & 28.7 & 29.2 & 29.2 & & 17.9 & 17.8 & 17.8 \\
WavKAN       & 29.1 & 32.1 & 29.4 & & 20.2 & 22.3 & 22.5 \\
ReLU-KAN     & 33.4 & 37.1 & 37.1 & & 18.7 & 22.0 & 22.0 \\
RationalKAN  & 33.1 & 34.8 & 34.8 & & 20.1 & 23.5 & 23.5 \\
\midrule
MLP (small)  & 37.4 & 37.2 & 37.2 & & 22.3 & 25.2 & 25.2 \\
MLP (matched) & 39.9 & 40.8 & 40.8 & & 23.0 & 25.7 & 25.7 \\
1D CNN       & 44.6 & 48.2 & \textbf{51.8} & & 31.1 & 33.4 & \textbf{38.2} \\
BiLSTM       & 25.2 & 28.6 & 28.6 & & 20.1 & 21.9 & 21.9 \\
\bottomrule
\end{tabular}
\end{table}

\begin{table*}[t]
\centering
\caption{Cross-environment results on MultiEnv (accuracy, \%). E$_a\rightarrow$E$_b$: trained on 80\% of E$_a$ (epoch selected on the other 20\% of E$_a$), tested on 20\% of E$_b$. Same: validation accuracy in the training environment, mean over the three runs. Drop: Same $-$ cross-environment mean. Best per column in bold.}
\label{tab:cross}
\begin{tabular}{@{}l cccccc c ccc@{}}
\toprule
Model & E1$\rightarrow$E2 & E1$\rightarrow$E3 & E2$\rightarrow$E1 & E2$\rightarrow$E3 & E3$\rightarrow$E1 & E3$\rightarrow$E2 & & Cross mean & Cross F1 & Same / Drop \\
\midrule
FasterKAN    & 29.7 & 37.7 & 26.5 & 28.7 & 42.3 & 38.0 & & 33.8 & 20.7 & 93.4 / 59.6 \\
EfficientKAN & 22.3 & 36.3 & 36.2 & 28.5 & 41.0 & 37.8 & & 33.7 & 19.0 & 92.4 / 58.8 \\
ReLU-KAN     & 22.7 & 39.2 & 28.0 & 28.8 & 43.2 & 38.7 & & 33.4 & 18.7 & 92.6 / 59.1 \\
RationalKAN  & 24.2 & 39.8 & 30.3 & 24.7 & 44.2 & 35.7 & & 33.1 & 20.1 & 91.2 / 58.0 \\
BSRBF-KAN    & 30.2 & 37.8 & 22.3 & 26.8 & 41.7 & 36.7 & & 32.6 & 18.9 & 92.3 / 59.7 \\
FastKAN      & 31.2 & 35.8 & 23.2 & 25.2 & 40.7 & 34.8 & & 31.8 & 19.2 & 92.6 / 60.8 \\
JacobiKAN    & 23.0 & 36.3 & 28.0 & 22.7 & 42.5 & 26.5 & & 29.8 & 20.0 & 91.1 / 61.3 \\
WavKAN       & 19.2 & 31.0 & 24.2 & 26.2 & 43.7 & 30.3 & & 29.1 & 20.2 & 93.6 / 64.5 \\
FourierKAN   & 20.0 & 35.2 & 28.7 & 24.7 & 37.3 & 26.3 & & 28.7 & 17.9 & 90.2 / 61.5 \\
ChebyKAN     & 20.3 & 31.5 & 27.2 & 24.3 & 41.3 & 23.5 & & 28.0 & 19.2 & 91.4 / 63.4 \\
\midrule
MLP (small)  & 25.0 & 40.2 & 34.5 & 35.0 & 44.8 & 44.8 & & 37.4 & 22.3 & 89.4 / 52.0 \\
MLP (matched) & 25.8 & 44.7 & \textbf{40.0} & \textbf{40.7} & 44.8 & 43.2 & & 39.9 & 23.0 & 91.8 / 52.0 \\
1D CNN       & \textbf{45.7} & \textbf{52.5} & 34.3 & 33.0 & \textbf{53.5} & \textbf{48.5} & & \textbf{44.6} & \textbf{31.1} & 96.7 / 52.1 \\
BiLSTM       & 14.7 & 30.8 & 21.3 & 22.3 & 32.5 & 29.5 & & 25.2 & 20.1 & 83.2 / 58.0 \\
\bottomrule
\end{tabular}
\end{table*}

\subsection{Ablation: Basis Versus Normalization and Residual}\label{sec:ablation}
Table~\ref{tab:ablation} compares, for every basis, the published variant with its basis-only and basis+BN versions (Section~\ref{sec:controlled}) on MultiEnv. Under the identical basis-only wrapper, same-environment accuracy ranges from 88.4\% to 93.4\% (mean 91.1\%, against 92.1\% for the published variants) and cross-environment accuracy from 28.9\% to 37.8\% (mean 32.4\%, against 31.4\%). The basis therefore still matters, but the ranking changes. WavKAN falls from first to ninth within an environment (89.3\%), whereas FasterKAN (93.4\%) and JacobiKAN (92.2\%) lead. Removing only WavKAN's BatchNorm already lowers it from 93.6\% to 91.4\%, so its within-environment lead stems largely from BatchNorm and the residual branch rather than from the wavelet basis.

Adding BatchNorm to every basis has no consistent effect within an environment (between $-5.7$ and $+4.3$ points, mean $-0.8$), but it lowers cross-environment accuracy for nine of the ten bases (mean $-3.7$ points). Conversely, the basis-only WavKAN transfers best of all KAN configurations (37.8\%). BatchNorm thus explains both of WavKAN's distinctive results: its lead within an environment and its weak transfer across environments. Under target normalization the basis-only versions reach 31.4--37.6\% (Table~\ref{tab:ablation}, last column), still below the majority-class rate. As a sanity check, the basis-only FasterKAN reproduces the published FasterKAN exactly, since it already has this structure.

\begin{table}[t]
\centering
\caption{Ablation on MultiEnv (accuracy \%, mean over the three training environments). Same: validation in the training environment; Cross: test on the other two environments; Tgt: cross with target normalization. Basis only: LayerNorm before every layer, no residual, no BatchNorm; +BN: basis only plus BatchNorm after every layer.}
\label{tab:ablation}
\setlength{\tabcolsep}{2.2pt}
\resizebox{\columnwidth}{!}{%
\begin{tabular}{@{}l cc c cc c cc c c@{}}
\toprule
 & \multicolumn{2}{c}{Published} & & \multicolumn{2}{c}{Basis only} & & \multicolumn{2}{c}{+BN} & & Basis only \\
\cmidrule{2-3}\cmidrule{5-6}\cmidrule{8-9}\cmidrule{11-11}
Basis & Same & Cross & & Same & Cross & & Same & Cross & & Cross, Tgt \\
\midrule
EfficientKAN & 92.4 & 33.7 & & 90.2 & 30.1 & & 90.9 & 29.2 & & 32.7 \\
FastKAN      & 92.6 & 31.8 & & 91.9 & 31.4 & & 90.9 & 26.4 & & 34.4 \\
FasterKAN    & 93.4 & 33.8 & & 93.4 & 33.8 & & 94.4 & 28.5 & & 35.4 \\
BSRBF-KAN    & 92.3 & 32.6 & & 90.7 & 31.2 & & 89.2 & 23.8 & & 33.3 \\
ChebyKAN     & 91.4 & 28.0 & & 90.9 & 30.6 & & 85.2 & 31.6 & & 32.6 \\
JacobiKAN    & 91.1 & 29.8 & & 92.2 & 33.3 & & 88.3 & 27.1 & & 37.6 \\
FourierKAN   & 90.2 & 28.7 & & 91.9 & 28.9 & & 88.4 & 25.4 & & 31.9 \\
WavKAN       & 93.6 & 29.1 & & 89.3 & 37.8 & & 88.8 & 34.1 & & 37.5 \\
ReLU-KAN     & 92.6 & 33.4 & & 91.8 & 34.9 & & 93.8 & 29.6 & & 35.9 \\
RationalKAN  & 91.2 & 33.1 & & 88.4 & 32.1 & & 92.7 & 31.3 & & 31.4 \\
\midrule
Mean         & 92.1 & 31.4 & & 91.1 & 32.4 & & 90.3 & 28.7 & & 34.3 \\
\bottomrule
\end{tabular}}
\end{table}

\subsection{Discussion}
Taken together, the controlled comparisons qualify the per-variant results. Within an environment, the published variants differ by at most 3.3 points on MultiEnv, the basis-only versions by 5.0 points, and the parameter-matched MLP falls inside this range; the choice of basis is thus a second-order factor compared with normalization, residual design and, above all, the use of temporal feature extraction, which lets the CNN outperform every flattened-input classifier, in line with the strong results of temporal convolutional models for CSI-based HAR~\cite{quy2026bitcn,quy2025pacsi}. On MINE lab the polynomial and Fourier bases remain clearly worse than the others under both splits (Table~\ref{tab:grouped}), consistent with the hypothesis that globally supported bases cope worse with thousands of correlated inputs and few training samples; we did not run the ablation on MINE lab, so this remains a hypothesis. Across environments no KAN configuration reaches the majority-class rate, with or without target normalization.

\section{Limitations and Future Work}\label{sec:limits}

\textbf{Statistical uncertainty.} All results, including the ablation and the recording-level splits, come from one split and one random seed, and the best epoch is selected on the validation set on which within-dataset results are reported. With 600 validation samples per MultiEnv environment one sample corresponds to 0.17 points; with about 210 on MINE lab to 0.5 points, and the binomial standard error at 87\% accuracy is about 2.4 points. Many pairwise differences are therefore not significant. Future versions will report mean and standard deviation over repeated $k$-fold cross-validation with held-out test sets.

\textbf{Subject and session leakage.} Packet hashing detects overlapping windows but not the same subject or session in training and validation data. None of our splits is subject-independent; subject-level splits would require subject identifiers, which are not available for all datasets.

\textbf{Baselines and ablation scope.} We include two MLPs, a 1D CNN and a BiLSTM, but no Transformer model~\cite{li2021that}, and the baselines were not tuned. The ablation controls normalization and residual design but not every implementation detail, and it was run on MultiEnv only. Basis hyperparameters (grid size, degree, wavelet type) were taken from the original implementations and not tuned for CSI.

\textbf{Interpretability.} Interpretability of the learned edge functions is a main motivation for KANs, but we did not evaluate it; whether KANs reveal informative subcarriers or time segments of CSI remains open.

\textbf{Input representation.} We use amplitude only, a fixed time pooling, and flatten the input, which discards the time--subcarrier structure. Our CNN results suggest that combining convolutional or attention-based feature extractors~\cite{li2021that,quy2025pacsi,quy2026bitcn} with KAN heads, adding CSI phase, and domain adaptation for cross-environment robustness~\cite{quy2026sd2anet} are the most promising directions. Evaluating KANs on newer multi-environment Wi-Fi 6 CSI data~\cite{thai2026wifi6} would test whether our findings hold for current hardware.

\section{Conclusion}\label{sec:conclusion}

We presented KAN-WiFi, a systematic benchmark of Kolmogorov--Arnold Networks for Wi-Fi CSI-based human activity recognition, covering ten variants spanning seven basis families on three datasets, four non-KAN baselines, a controlled ablation, recording-level splits and cross-environment tests with target-environment normalization. Within an environment, KANs on flattened CSI amplitude outperform a small MLP on MultiEnv but not on MINE lab, perform on par with a parameter-matched MLP, and are outperformed by a much smaller 1D CNN; the differences among the leading KANs are within the uncertainty of a single split. The ablation shows that normalization and residual design shape the results as much as the basis: WavKAN's within-environment lead and its weak cross-environment transfer are both largely due to BatchNorm. Window overlap in random splits of sliding-window datasets clearly inflated StanWiFi accuracy but did not measurably inflate MINE lab accuracy. Across environments, no tested KAN configuration reaches the majority-class rate, even with unlabeled target-environment normalization, whereas a CNN with AdaBN does. For the tested pipeline, KANs are therefore not preferable to MLPs or convolutional models on accuracy, robustness or cost; their potential advantage in interpretability remains to be demonstrated. We release our code, splits and evaluation protocols to support more rigorous research on KANs for wireless sensing.

\section*{Code and Data Availability}
Code for all ten KAN variants, training, cross-environment evaluation, overlap analysis and figure generation is available at \url{https://github.com/thai-duy-quy/KAN-WiFI}. MultiEnv is available from~\cite{multienv_data} and StanWiFi from~\cite{stanwifi_code}; the MINE lab dataset is available from the authors on request~\cite{quy2025pacsi}.

\bibliographystyle{IEEEtran}
\bibliography{references}

\end{document}